\documentclass[11pt,a4paper]{article}
\usepackage[T1]{fontenc}
\usepackage[utf8]{inputenc}
\usepackage{lmodern,amsmath,amssymb,booktabs,array,microtype}
\usepackage[margin=2.5cm]{geometry}
\usepackage{xcolor,hyperref,graphicx}
\usepackage{placeins}
\usepackage{url}
\usepackage{float}
\hypersetup{  colorlinks=true,  citecolor=blue,  linkcolor=blue,  urlcolor=blue}
\newcommand{\Z}{\mathbb Z}
\newcommand{\R}{\mathbb R}
\newcommand{\HH}{\mathbb H}
\newcommand{\ii}{\mathrm i}

\title{Spectrum of the Cayley graph of the $B_3$ three-strand braid group}
\author{%
R\'emy Mosseri\\[6pt]
{\small Sorbonne Université, CNRS,}\\
{\small Laboratoire de Physique Théorique de la Matière Condensée, LPTMC}\\
{\small F-75005 Paris, France}\\[4pt]
{\small\href{mailto:remy.mosseri@cnrs.fr}
           {\texttt{remy.mosseri@cnrs.fr}}}
}
\date{}

\begin{document}
\maketitle
\begin{abstract}
We compute the spectrum of the adjacency matrix of a Cayley graph of the three-strand braid group $B_3$. The graph can be embedded in the three-dimensional homogeneous space $\HH^2\times\mathbb R$, with a periodic structure along the $\R$ direction. Bloch's theorem decomposes the spectral problem
into independent sectors labelled by a vertical momentum $k$. Each sector is described by an operator on a tree of triangles  with
$k$-dependent hopping amplitudes. A self-consistent calculation of the local Green function allows us to compute the $k$-dependent spectrum $\rho(E,k)$ and then the full spectrum $\rho(E)$ upon integrating over the one-dimensional Brillouin zone associated with $k$. The spectrum displays some discrete levels at particular values of $k$, and related logarithmic singularities in $\rho(E)$. We also discuss dynamical properties (both classical and quantum), and the consequences of some interesting closed boundary conditions.

\end{abstract}

\section{Introduction}
Braid groups provide a common language for describing exchanges and entanglement in several areas of physics. A braid can be visualized as trajectories of particles moving in a plane, with time as the third coordinate. When collisions are excluded, continuous deformations preserve their braid; successive motions are combined by concatenation.
Unlike permutations, braids retain how particles move around one another, and the order of exchanges generally matters. In two dimensions this allows quantum statistics beyond bosons and fermions \cite{LM}.
Non-Abelian anyons represent exchanges by noncommuting matrices, providing a basis for topological quantum computation \cite{Nayak}. The group $B_3$ already acts on a qubit encoded in three Fibonacci anyons \cite{Bonesteel,Mosseri08}. 

In classical statistical physics, braids describe entangled directed lines and planar Brownian trajectories, whose complexity can be studied through random walks \cite{NGV,NVBrownian}. In fluid mechanics, stirrer and vortex trajectories define braids that constrain material-line stretching and mixing \cite{Thiffeault,Boyland}.

Braid groups are generated by elementary (Artin) crossings, usually denoted  by $\sigma_i$, exchanging neighbouring strands $i$ and $i+1$. Other group generators can be used, as will be the case in the present work.  From the set of generators, an oriented Cayley graph is defined, whose vertices are the group elements, and whose edges represent the action of a generator. Group elements are given by words formed by the generators (and their inverses), and these words are mapped onto paths in the Cayley graph. This also gives a notion of distance in the braid group, computed from the shortest path between two vertices.

In this paper we compute the spectrum of the adjacency matrix of the Cayley graph of the braid group $B_3$. We use a particular choice of generators with an associated geometric representation given by Nechaev and Voituriez \cite{NV,V} which allows a nice  embedding in a three-dimensional homogeneous space $\HH^2\times\R$, with a periodic structure along the $\R$ direction.

This periodicity allows us to decompose  the spectral problem into independent sectors labelled by a vertical quasi-momentum $k$. In each sector, the spectral problem amounts to solving a  tight-binding problem defined on a tree of triangles in the hyperbolic plane $\HH_2$, related to polygonal Bethe lattices for which an exact calculation is possible \cite{VM}. . 

Earlier work has often focused on random walks and word complexity. The \emph{rate of escape} is the asymptotic growth of the shortest distance from the starting vertex per random-walk step. Mairesse and Math\'eus obtain explicit escape rates for free products of cyclic groups \cite{MMfree}. In a separate work they calculate escape rates in $B_3$ with Artin steps $\sigma_1^{\pm1},\sigma_2^{\pm1}$ \cite{MMray}. In this paper we show how the knowledge of the adjacency matrix spectrum, and its singularities, leads to a better understanding of $B_3$ dynamical properties

The plan of this paper is the following. In Sec.~\ref{sec:braidcayleygraph}, we present the $B_3$ generators and the related Cayley graph, embedded in the homogeneous $\HH^2\times\R$ space, with further details in appendix~\ref{app:geometry}. The graph spectrum is then computed in Sec.~\ref{sec:spectrum}, with the $k$-dependent spectrum $\rho(E,k)$ and the full density of states $\rho(E)$. The probability of returning to the origin for a random walk on the graph is then computed in Sec.~\ref{sec:return-twists}, as well as the drift in Sec.~\ref{sec:drift}. In Sec.~\ref{sec:quantum-return} the quantum return probability on the graph is computed. Finally, we discuss a particular boundary identification in Sec.~\ref{sec:closures}, complemented by other identifications discussed in Appendix~\ref{app:other closures}. In Appendix~\ref{app:further-graphs}, two other regular graphs in $\HH^2\times\R$ are studied.

\section{From braid generators to a periodic Cayley graph}
\label{sec:braidcayleygraph}

\subsection{The three-strand braid group $B_3$}

Following Artin, $B_3$ is generated by the elementary crossings $\sigma_1,\sigma_2$ and their inverses, satisfying the braid relation:

 $$
B_3=\langle\sigma_1,\sigma_2\mid
\sigma_1\sigma_2\sigma_1=\sigma_2\sigma_1\sigma_2\rangle.
$$

The three-strand braid group is particularly suitable for a geometrical approach. Its \emph{centre} consists of the elements commuting with
every group element. For $B_3$, this centre is generated by a complete twist:
\begin{equation}
Z=(\sigma_1\sigma_2)^3=(\sigma_1\sigma_2\sigma_1)^2.
\end{equation}
The centre is infinite cyclic: all powers $Z^m$, $m\in\Z$, are distinct. No nonzero number of complete twists is the identity in the ordinary
braid group. The quotient by the centre forgets these twists, as expressed by the short exact sequence:
\begin{equation}
1\longrightarrow\langle Z\rangle\simeq\Z
\longrightarrow B_3\longrightarrow PSL(2,\Z)\longrightarrow1.
\label{eq:extension}
\end{equation}

The quotient $\mathrm{PSL}(2,\mathbb Z)$ is the modular group, equivalently the Hecke triangle group $\mathcal{H}(3)\simeq\mathbb Z_2*\mathbb Z_3$.

The inclusion $\langle Z\rangle\hookrightarrow B_3$ identifies the full twists as a subgroup of $B_3$. The projection $B_3\to\mathrm{PSL}(2,\mathbb Z)$ is surjective, and its kernel is precisely $\langle Z\rangle$. Thus two braids have the same projection if and only if
they differ by a power of $Z$.  Since the twist $Z$ commutes with every braid, this defines a so-called  \emph{central extension} of the modular group. 

\subsection{The $B_3$ Cayley graph, with new generators $\{a,b\}$}
\label{sec:cayleygraph}

\begin{figure}
\centering
\includegraphics[width=0.8\columnwidth]{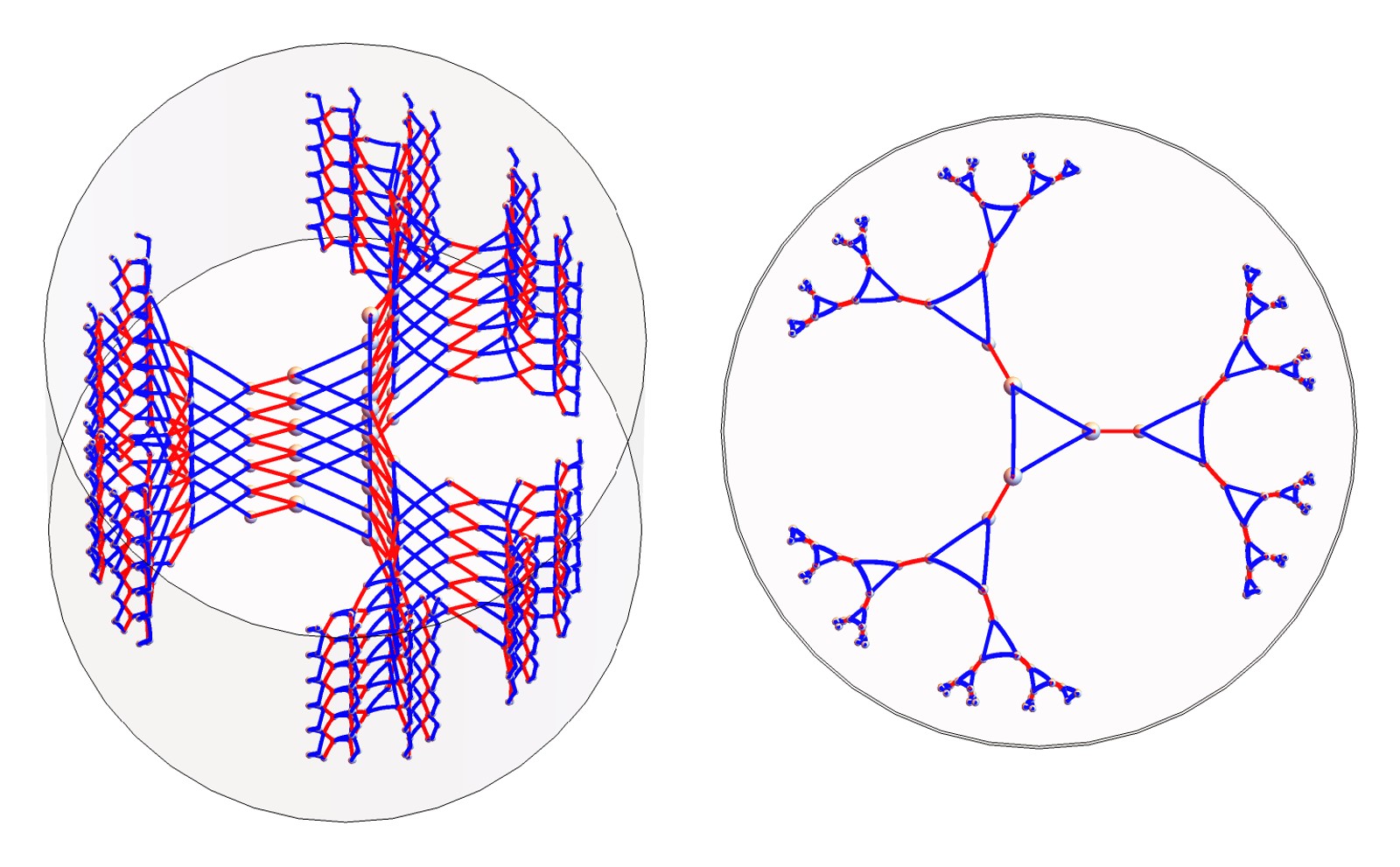}
\vspace{1mm}

\caption{
(Color online)
Left: embedding into $\HH^2\times\R$ of $\Gamma_3$, the unoriented Cayley graph of $B_3$ generated by $a,b$. The $\HH^2$ part is shown in the unit disk Poincaré representation, the product with $\R$ leading to a cylinder. 
Blue edges correspond to $b$ and red edges to  $a$.
The complete twist $Z=a^2=b^3$ corresponds to a vertical displacement.
Right: The projection onto $\HH^2$ is a tree of triangles associated with the Hecke group $\mathcal{H}(3)$. 
}
\label{fig:B3 graph}

\end{figure}

We follow the Cayley graph description given by Nechaev and Voituriez in terms of another set of generators,  $\{a,b\}$, and an explicit use of the above central extension~\cite{NV,V}.

Set
\begin{equation}
a=\sigma_1\sigma_2\sigma_1,\qquad b=\sigma_1\sigma_2.
\end{equation}
Then $B_3$ has the following presentation
\begin{equation}
B_3=\langle a,b\mid a^2=b^3\rangle,\qquad Z=a^2=b^3,
\end{equation}
and conversely
\begin{equation}
\sigma_1=b^{-1}a,\qquad \sigma_2=a^{-1}b^2.
\label{eq:inverse}
\end{equation}

An elementary Artin step is therefore generally a longer path in the $a,b$ graph.

We use the generators $a,b$ of $B_3$ and construct the Cayley graph associated with the symmetric generating set $S=\{a,a^{-1},b,b^{-1}\}$.  The full graph has four neighbours per vertex.

The central extension allows us to distinguish a vertical $\mathbb Z$ direction associated with full twists from the projected graph of $\mathrm{PSL}(2,\mathbb Z)$ in the hyperbolic plane; it is therefore natural to embed the Cayley graph in the  $\HH^2 \times \mathbb R$ $3$-dimensional space, which is one of  Thurston's eight homogeneous three-dimensional spaces~\cite{Scott83}.

We use a regular embedding, with three different heights per vertical period, corresponding to successive applications of the generator $b$. Successive twists appear as successive vertical translations by $3$. The generators connect different heights and produce a helicoidal graph, periodic vertically.

 In the following, we shall however discard the edge orientation and consider the unoriented  Cayley graph of $B_3$, denoted $\Gamma_3$, whose  adjacency matrix spectrum will be computed.

Figure~\ref{fig:B3 graph} shows such an embedding, with the $a$ edges drawn in red and the $b$ edges  drawn in blue. The horizontal $\HH^2$ is shown with the Poincaré unit disk representation, so that $\mathbb H^2\times\mathbb R$ is represented inside a cylinder.

On the quotient graph $\mathcal{H}(3)$, $\bar a^2=\bar b^3=e$. The $b$ edges form triangles with vertices locally labelled $A,B,C$, and the $a$ edges join neighbouring triangles. Contracting each triangle gives a trivalent tree. In the full graph, triangles lift to helices:
three $b$ steps return to the same projected vertex but produce one complete twist. Two $a$ steps produce the same twist.

Choose the vertical unit so that a $b$ step has displacement $1$ and an $a$ step displacement $3/2$. Both $b^3$ and $a^2$ translate by $3$.
The  generator $a$ connects neighbouring helices; since $a^2=b^3$, these neighbouring helices have a relative vertical displacement of $1/2$ to accommodate the $a$ links. On the quotient graph $\mathcal{H}_3$, this leads us to consider two sub-families of triangles which alternate along the tree of triangles

The shortest nontrivial circuit, excluding backtracking, has length five:
\begin{equation}
a^2b^{-3}=e.
\label{eq:pentagon}
\end{equation}

Two $a$ steps raise the height by $3$, and three $b^{-1}$ steps lower it by $3$. Neither part alone closes in the full graph.

\section{Spectrum of the $\Gamma_3$ adjacency matrix}
\label{sec:spectrum}

\begin{figure}
\centering
\includegraphics[width=0.9\columnwidth]{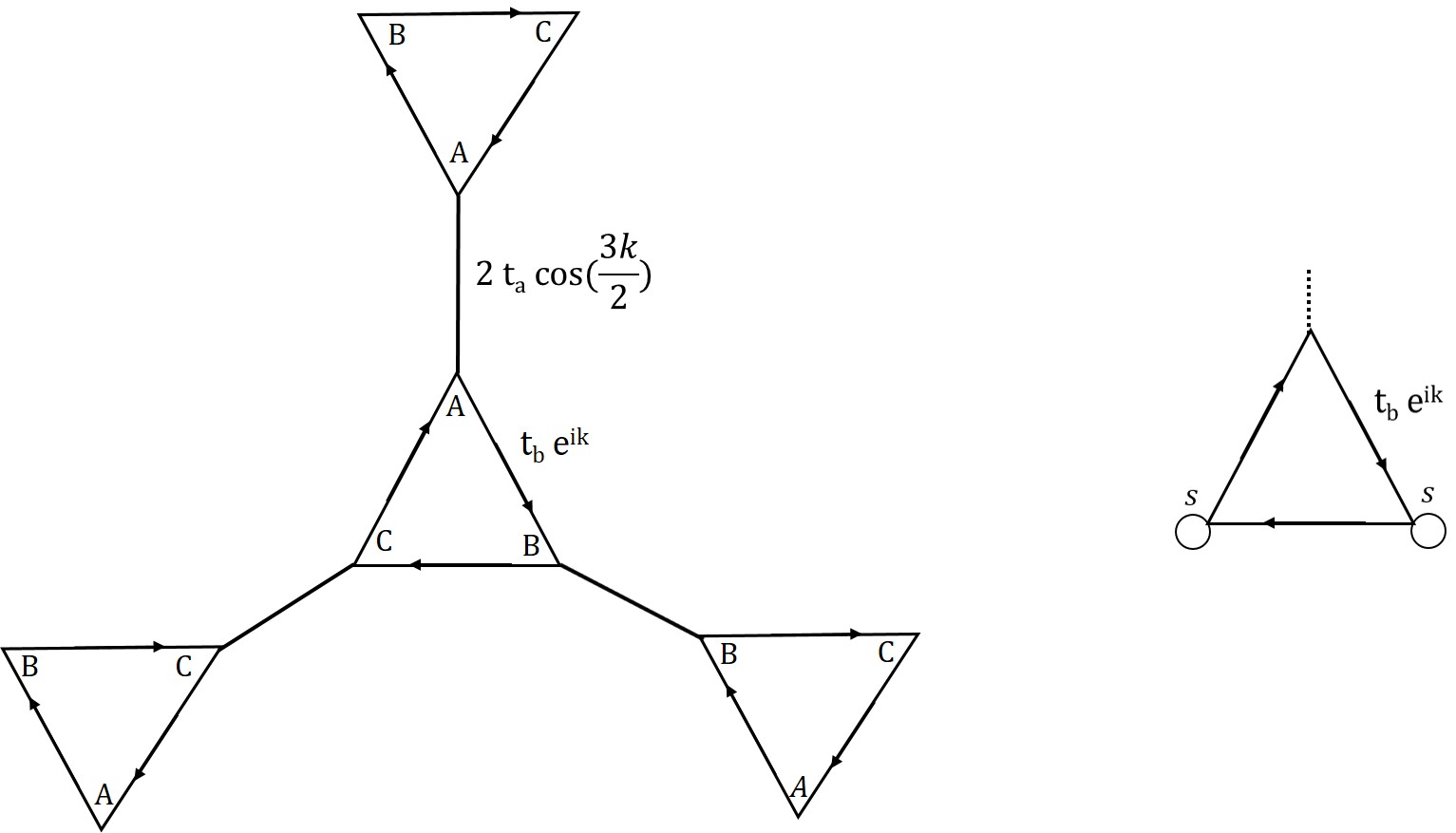}

\vspace{1mm}

\caption{
Cluster used to calculate $g_{AA}(z,k)$. Intra-triangle arrows carry $t_be^{\ii k}$ and reverse arrows $t_be^{-\ii k}$; bridges have amplitude $w(k)$. Left: The $k$-sectors are defined on a tree of triangles connected by bridges,  the quotient graph $\mathcal{H}_3$. Right:
The bridge leaving $A$ is removed and the outgoing branches at $B,C$
are replaced by the same self-energy $s$.
}
\label{fig:cavite}

\end{figure}

We build a tight-binding Hamiltonian with potentially different hopping amplitudes $t_a$ and $t_b$ along edges corresponding to the two generators. As discussed above, and shown in Fig.~\ref{fig:B3 graph} and Fig.~\ref{fig:cavite}, the quotient graph $\mathcal{H}(3)$ is a tree of triangles, with three types of sites ($A,B,C)$, such that inter-triangle edges connect sites of the same type.

The vertices of $\Gamma_3$  define an infinite basis for the Hilbert space, with elements written as  kets

$$
\{|A,q,j\rangle, |B,q,j\rangle,|C,q,j\rangle\}
$$

 where $q$ labels a triangle in  $\mathcal{H}(3)$, and $j \in \mathbb Z$ the integer label introduced above   for the  vertical coordinate in $\Gamma_3$.

\begin{align}
H={}&t_b\sum_q\sum_{j\in\mathbb Z}
\Bigl(
 |B,q,j\rangle\langle A,q,j|
 +|C,q,j\rangle\langle B,q,j|
 +|A,q,j+1\rangle\langle C,q,j|
\Bigr)
\nonumber\\
&+t_a\sum_{\alpha=A,B,C}
\sum_{(q_+,q_-)\in\mathcal E_\alpha}
\sum_{j\in\mathbb Z}
\Bigl(
 |\alpha,q_-,j\rangle\langle\alpha,q_+,j|
 +|\alpha,q_-,j-1\rangle\langle\alpha,q_+,j|
\Bigr)
+\mathrm{H.c.}
\label{eq:tight-binding}
\end{align}

The set $\mathcal E_\alpha$ contains neighbouring projected triangles connected through vertices of the same type $\alpha$. Each pair is counted once, with $q_+$ and $q_-$ belonging to the two sublattices of the tree of triangles. Their vertical offsets are respectively $0$ and $3/2$. The two inter-triangle terms therefore describe upward and downward hops of height $3/2$.

For $t_a=t_b=1$ it is the ordinary adjacency matrix. 

The graph and $H$ are invariant under vertical translation by $3$. We take into account the vertical periodicity and form three types of (unnormalized) "Bloch" functions for one family of helices above an $\mathcal{H}_3$ triangle,

\begin{align}
|\Psi_A(k,q)\rangle
 &= \sum_{j\in\mathbb{Z}}
 e^{\mathrm{i}k(3j)} |A,q,j\rangle,
\nonumber\\
|\Psi_B(k,q)\rangle
 &= \sum_{j\in\mathbb{Z}}
 e^{\mathrm{i}k(3j+1)} |B,q,j\rangle,
\nonumber\\
|\Psi_C(k,q)\rangle
 &= \sum_{j\in\mathbb{Z}}
 e^{\mathrm{i}k(3j+2)} |C,q,j\rangle.
\label{eq:Bloch-functions}
\end{align}

Here $|\alpha,q,j\rangle$ denotes the localized state at vertex $\alpha=A,B,C$ of the projected triangle $q$, at height $3j+z_\alpha$, with
$z_A=0$, $z_B=1$ and $z_C=2$. For the second family of triangles, a similar set of Bloch functions is defined, differing from the former by a global phase to accommodate the vertical offset.

For fixed $k$, these Bloch sums, indexed by $\alpha$ and $q$, form a basis of the corresponding sector.

In each $k$ sector, an oriented $b$ edge carries $t_be^{\ii k}$ and its reverse $t_be^{-\ii k}$. The two $a$ passages projecting onto a bridge contribute 

\begin{equation}
w(k)=t_a(e^{3\ii k/2}+e^{-3\ii k/2})
=2t_a\cos(3k/2).
\label{eq:w}
\end{equation}
Each sector is thus an operator on the same tree of triangles, with phase-dependent intra-triangle hopping and real bridge amplitude.

As proposed by Voituriez~\cite{V}, the $\Gamma_3$ spectral problem can be given a secondary  magnetic, interpretation:  the phase $e^{\ii k}$ can be viewed as a Peierls term associated with a vertical magnetic field acting on the quotient graph $\mathcal{H}_3$.

\subsection{Green function  calculation}
\label{sec:Green function}

In each $k$ sector, a local density of states (LDOS) at energy $E$ associated with any state $|\alpha\rangle$ is then given by 
%
\begin{equation}
\rho_\alpha(E,k)=-\frac{1}{\pi} \lim_{\eta \rightarrow 0^+} {\rm Im}[G(E+{\rm i} \, \eta,k)]_{\alpha \alpha},
\label{eq:rhodeEetk}
\end{equation}

We set  $z=E+\ii\eta$, $\eta>0$; the local density of states  is the same at every full-graph vertex by homogeneity. 

We follow the two-step polygonal recursive method described in  Appendix B of \cite{VM}. On a given triangle, first remove the bridge leaving vertex $A$, keeping all three edges of the triangle (see Fig.~\ref{fig:cavite}). Replace the branches leaving $B,C$ by equal self-energies $s(z,k)$. Their equality follows from the equivalence of the rooted branches. Let $g_{AA}$ denote the local Green function of this auxiliary graph, with one external link removed. The cut separates two components because the contracted graph is a tree. Here $g_{BA}$ and $g_{CA}$ are the corresponding off-diagonal elements within the retained triangle.

The identity $zg=I+Hg$ gives
\begin{align}
z g_{AA}&=1+t_b e^{\ii k}g_{BA}
             +t_b e^{-\ii k}g_{CA},\nonumber\\
(z-s)g_{BA}&=t_b e^{-\ii k}g_{AA}
             +t_b e^{\ii k}g_{CA},\label{eq:three}\\
(z-s)g_{CA}&=t_b e^{\ii k}g_{AA}
             +t_b e^{-\ii k}g_{BA}.\nonumber
\end{align}
Eliminating the off-diagonal elements gives
\begin{equation}
g_{AA}=
\frac{(z-s)^2-t_b^2}
{z[(z-s)^2-t_b^2]-2t_b^2(z-s)-2t_b^3\cos(3k)}.
\label{eq:g}
\end{equation}
 The term $2t_b^3\cos(3k)$ combines paths around the projected triangle in opposite directions: their hopping products are $t_b^3e^{3\ii k}$
and $t_b^3e^{-3\ii k}$. In the full graph these paths translate vertically by $+3$ and $-3$; the phases are their Bloch factors.

The branch connected by a bridge is itself an identical auxiliary graph with its joining link removed, hence the self-consistency condition is

\begin{equation}
s(z,k)=w(k)^2g_{AA}(z,k),
\end{equation}
where $w(k)=2t_a\cos(3k/2)$.

The self-energy is determined entirely from the auxiliary Green function, before restoring the missing bridge. Substituting $g_{AA}$ into the self-consistency condition eventually leads,  with $t=t_b$ and $c=\cos(3k)$, to the cubic equation:

\begin{align}
0={}&zs^3+(2t^2-2z^2-w^2)s^2
\nonumber\\
&+(z^3-3zt^2+2zw^2-2t^3c)s
-w^2(z^2-t^2).
\label{eq:cubic}
\end{align}

Once the self-energy has been determined, restoring the missing bridge gives the full local Green function,
\begin{equation}
G_{AA}
=\frac{1}{g_{AA}^{-1}-s}
=\frac{g_{AA}}{1-sg_{AA}}.
\end{equation}

For $w\ne0$, substituting $g_{AA}=s/w^2$ yields
\begin{equation}
G_{AA}(z,k)=\frac{s(z,k)}{w(k)^2-s(z,k)^2}.
\label{eq:Gfroms}
\end{equation}

Thus $G_{AA}$ can be reconstructed directly from the self-energy. At $w=0$, the bridge is absent, $s=0$ and $G_{AA}=g_{AA}$; one should then use

\begin{equation}
G_{AA}(z,k)=\frac{[z-s(z,k)]^2-t_b^2}
{[z-s(z,k)]^3-3t_b^2[z-s(z,k)]-2t_b^3\cos(3k)}.
\label{eq:Gexplicit}
\end{equation}

 rather than Eq.~\eqref{eq:Gfroms}.

The cubic equation generally has three roots, but only one branch corresponds to the Green function of the hopping operator. With the convention $G(z)=(z-H)^{-1}$, diagonal Green functions are analytic and have negative imaginary part for $\operatorname{Im}z>0$. Since $s=w^2g_{AA}$, the physical branch is selected by
\[
s(z,k)\sim \frac{w(k)^2}{z}
\qquad (|z|\to\infty),
\]
and continued analytically throughout the upper half-plane. For $w\ne0$, this branch satisfies $\operatorname{Im}s<0$ and gives
$\operatorname{Im}G_{AA}<0$. The density of states is obtained by approaching the real axis from above.

For fixed $k$, the physical solution is a single analytic function in the upper half-plane. Its boundary values on the real axis describe both the spectral bands and the gaps. 

When $w=0$, the self-energy vanishes and Eq.~(17) gives the isolated-triangle Green function.

The Bloch-resolved density of states follows:

\begin{equation}
\rho(E,k)
=-\frac{1}{\pi}
\lim_{\eta\to0^+}
\operatorname{Im}G_{AA}(E+\mathrm{i}\eta,k).
\label{eq:rhodeEetk}
\end{equation}

Brillouin zone integration leads to the full $\Gamma_3$ density of states:

\begin{align}
\rho(E)&=\frac3{2\pi}\int_{-\pi/3}^{\pi/3}\rho(E,k)\,dk.
\label{eq:rho}
\end{align}

\begin{figure}
\centering
\includegraphics[width=0.45\columnwidth]{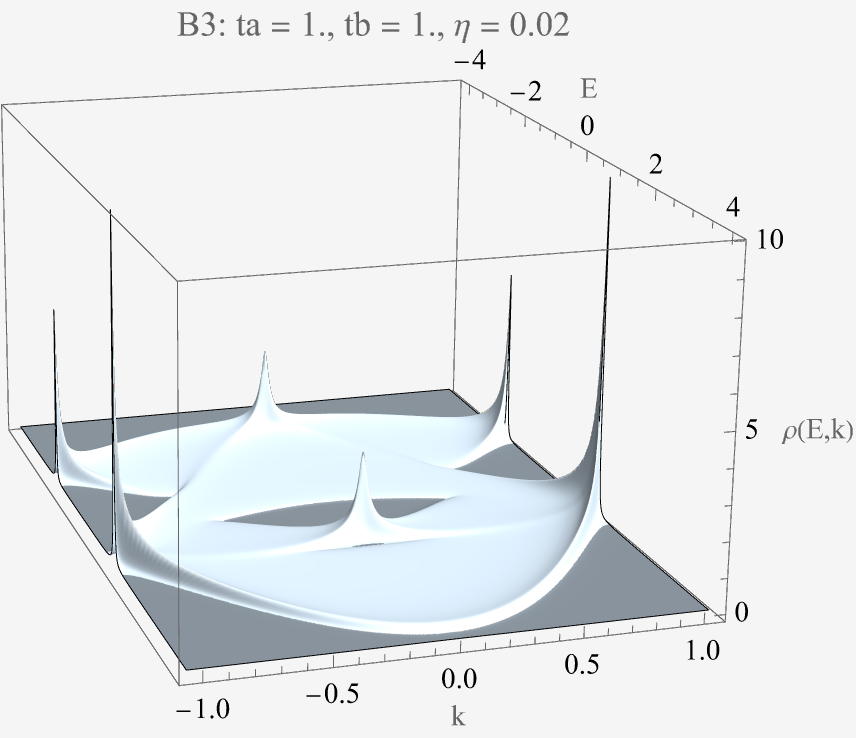}
\vspace{1mm}
\includegraphics[width=0.45\columnwidth]{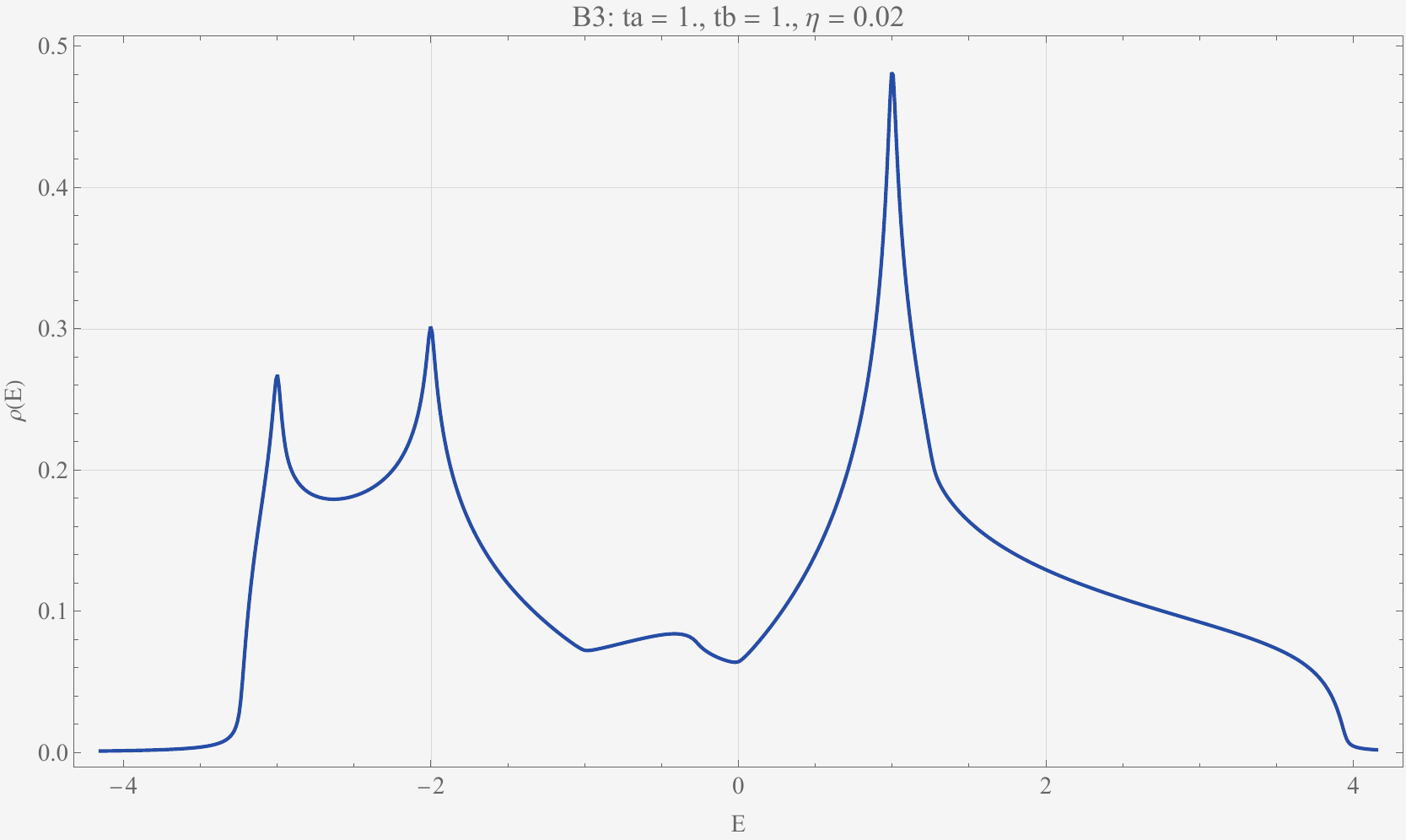}
\caption{
(Color online)
Left: Bloch-resolved density $\rho_\eta(E,k)$ for $t_a=t_b=1$.
The vertical Brillouin zone is $[-\pi/3,\pi/3]$.
Right: Full density of states. Both panels use $\eta=0.02$.
}
\label{fig:spectrum}

\end{figure}

Both $\rho(E,k)$ and $\rho(E)$ are shown in Fig.~\ref{fig:spectrum}. For plots we evaluate $G_{AA}$ at $z=E+\ii\eta$ with small finite
$\eta>0$. This convolves the spectral measure with a Lorentzian of half-width $\eta$, turning discrete levels and divergences into finite
peaks and producing tails outside the exact support. 

Appendix C analyzes Eq.~(19) and shows that $\rho(E)$ can be expressed analytically in terms of multivariate Lauricella functions.

\subsection{Description of the spectrum }

Let us now describe some features of the $k$-resolved spectrum and of the full density of states shown in Fig.~\ref{fig:spectrum}, in terms of singularities and band limits. Throughout this section  we set $t_a=t_b=1$.

We start by considering two special $k$ values, $k=0$ and $k=\pi/3$, for which poles are found. For intermediate Bloch momenta, $0<k<\pi/3$, the Green function has no isolated real poles. The discrete spectral contributions are therefore restricted to the two special momenta discussed below.

\subsubsection{Spectrum at $k=0$}

At $k=0$, we have $w^2=4$ and $\cos(3k)=1$. The numerator and denominator of the auxiliary Green function $g_{AA}$ share a common factor $z-s+1$. Cancelling this factor gives
\[
g_{AA}=\frac{z-s-1}{z(z-s-1)-2}.
\]
The self-consistency condition $s=4g_{AA}$ therefore reduces to the quadratic equation
\[
zs^2-(z^2-z+2)s+4(z-1)=0.
\]

\paragraph{Continuous spectrum}

The discriminant of the quadratic equation in $s$ is
\[
D(z)=(z^2-z+2)^2-16z(z-1).
\]
On the real axis, it factorizes as
\[
D(E)=
\bigl[E(E-1)-6-4\sqrt{2}\bigr]
\bigl[E(E-1)-6+4\sqrt{2}\bigr].
\]
The continuous spectrum corresponds to $D(E)<0$, where the physical self-energy acquires a negative imaginary part. Equivalently,
\[
6-4\sqrt{2}<E(E-1)<6+4\sqrt{2}.
\]
This gives the two continuous bands:

\[
\left[
\frac{1-\sqrt{25+16\sqrt2}}{2},
\frac{1-\sqrt{25-16\sqrt2}}{2}
\right],
\qquad
\left[
\frac{1+\sqrt{25-16\sqrt2}}{2},
\frac{1+\sqrt{25+16\sqrt2}}{2}
\right],
\]
whose numerical values are

\[
[-2.950631,-0.270160],\qquad [1.270160,3.950631].
\]

\paragraph{Discrete poles}

The full Green function is
\begin{equation}
G_{AA}(z,0)=\frac{s(z,0)}{4-s(z,0)^2}.
\end{equation}

Possible poles occur when $s=\pm2$. Substituting these values into the quadratic equation gives the candidate energies
\begin{equation}
\begin{aligned}
s=2 &: \quad z=1,\ 4,\\
s=-2 &: \quad z=0,\ -3.
\end{aligned}
\end{equation}
Only $z=1$ and $z=-3$ belong to the physical branch, yielding two poles at these energies.

A residue calculation shows that each pole carries a spectral weight \(1/6\).  The two discrete contributions therefore account
for one third of the total spectral weight, while the remaining two thirds belong to the continuous spectrum.

These discrete levels can also be analysed locally, in terms of their eigenstate components. With $a_j$ the component of the wave function at site $j$, the secular equations  for $k=0$ read:

\begin{equation}
\begin{aligned}
E a_A &= a_B + a_C + 2 a_{A'} \\
E a_{A'} &= a_{B'} + a_{C'}  + 2 a_A, 
\end{aligned}
\end{equation}

where $(A,B,C)$ and $(A',B',C')$ are  sites on neighbouring triangles connected by a link $A-A'$.

Whenever  $a_A+a_B+a_C=0$ (for all triangles), we have

\begin{equation}
\begin{aligned}
E a_A &= - a_A + 2 a_{A'} \\
E a_{A'} &= - a_A' + 2 a_A.
\end{aligned}
\end{equation}

There are two cases:

\begin{itemize}
\item 
$a_A = a_{A'}$ leading to  $E  = -1 + 2=1$
\item
 $a_A = -a_{A'}$ leading to  $E  = -1 - 2= -3$
\end{itemize}

An intuitive counting argument is consistent with these spectral weights. Per triangle, there are three amplitudes, one zero-sum condition, and $3/2$ bridge constraints, each bridge being shared by two triangles. Treating these constraints as independent leaves $1/2$ state per triangle for each level, corresponding to a weight of $1/6$ per vertex. On the infinite graph, this counting is only heuristic; the exact weights follow from the residues of the Green function.

At $k=0$, the operator acts on the Hecke graph $\mathcal H(3)$, the Cayley graph of $\mathrm{PSL}(2,\mathbb Z)$, with hopping amplitudes $2$ along the $a$ edges and $1$ along the $b$ edges. The spectrum of this operator has also been obtained by Karlsson and Kashaeva through a heat-kernel calculation \cite{KarlssonKashaeva}.

\subsubsection{Spectrum at the Brillouin-zone boundary $k=\pi/3$.}

At $k=\pi/3$, the effective coupling
\begin{equation}
w(k)=2\cos(3k/2)
\end{equation}
vanishes. The system consequently decomposes into independent triangular cells.  The three cyclic modes of each block have eigenvalues
\[
E_\ell=2\cos\left(k+\frac{2\pi\ell}{3}\right),
\qquad \ell=0,1,2.
\]
At $k=\pi/3$, these are $1,-2,1$, giving a nondegenerate level at $E=-2$ and a twofold-degenerate level at $E=1$.

The local Green function in this sector simply reads
\begin{equation}
G_{AA}(z,\pi/3)=
\frac{1}{3(z+2)}
+\frac{2}{3(z-1)}.
\end{equation}

The residues are therefore $1/3$ at $E=-2$ and $2/3$ at $E=1$. Recalling the analogy with a uniform transverse magnetic flux through the $\mathcal H_3$ graph \cite{V}, the destructive interference that disconnects the helices at $k=\pi/3$ is reminiscent of Aharonov--Bohm caging \cite{ABcages} at the corresponding flux value.

Note finally that these two special momenta exhibit distinct spectral structures. At $k=0$, two isolated eigenvalues, located outside the continuous bands, carry a total spectral weight of $1/3$. At the Brillouin-zone boundary, the vanishing intercell coupling produces a purely discrete spectrum, with all the spectral weight concentrated on the eigenvalues of the isolated triangular cells.

\subsubsection{Band limits and internal gaps}
\label{sec:bandlimits}
The upper edge of the full spectrum is attained for $k=0$. 

Indeed, the modulus of each hopping amplitude in $H(k)$ is bounded by the corresponding positive amplitude in  $H(0)$. Replacing any normalized state by its componentwise modulus therefore gives
\[
\langle\psi,H(k)\psi\rangle
\leq \langle|\psi|,H(0)|\psi|\rangle
\leq E_*.
\]
Since $E_*$ belongs to the spectrum of $H(0)$, it is the upper edge of the full spectrum.

We have obtained the upper edge $E_*=3.950630993$, showing that, as in two-dimensional hyperbolic tilings, the Perron value $E=4$ lies outside the spectrum.

The continuous-band boundaries do not account for discrete spectral levels. At $k=0$, the levels $E=-3$ and $E=1$, each of weight $1/6$, must be added to the two continuous bands. At $k=\pm\pi/3$, the continuous bands disappear altogether: the spectrum consists only of the levels
$E=-2$ and $E=1$, with weights $1/3$ and $2/3$, respectively.

The lower level $E=-3$ is isolated from the continuous bands in the sector $k=0$. In the density averaged over $k$, however, this energy
lies inside the spectrum and supports a logarithmic divergence, as discussed later in Sec.~\ref{sec:full density}.

Finally, although the full density of states $\rho(E)$ does not show an internal gap, such a gap is visible in $\rho(E,k)$. This feature can be understood by using an approach presented by Ducastelle~\cite{Ducastelle1974}, as discussed in Appendix~\ref{app:ducastelle-bounds}, where bounds for this internal gap are provided.

\subsection{Full density of states}
\label{sec:full density}
The Bloch-averaged density of states is displayed in Fig.~\ref{fig:spectrum}-right. It is asymmetric, as expected for a graph containing odd-membered circuits.

Having derived the $k$-dependent density of states $\rho(E,k)$ from the cubic equation (14), we sought an exact expression for $\rho(E)$.
 This is analyzed in  Appendix~\ref{app:analytic} where it is shown that $\rho(E)$ can be given in terms of  multivariable hypergeometric functions. 

$\rho(E)$ displays logarithmic singularities at $E=-3,-2,1$:

\begin{equation}
\rho(E)=C_j\log\frac1{|E-E_j|}+O(1),
\qquad
C_{-3}=\frac1{2\pi^2},\quad
C_{-2}=\frac{\sqrt2}{3\pi^2},\quad C_1=\frac1{\pi^2}.
\label{eq:logs}
\end{equation}

The coefficients can be derived by local expansions of the self-consistency equation near the relevant $(E,k)$ values (see Appendix~\ref{app:logarithmic}).

Although the singularities in $\rho(E)$ occur at the energies of the discrete levels identified in exceptional Bloch sectors, these levels alone carry no finite weight after integration over $k$. They should be distinguished from a flat band, whose energy remains constant over a set of quasi-momenta of nonzero measure and therefore contributes a discrete peak to the averaged density. Here, the divergences instead arise from the concentration of spectral weight in neighbouring sectors.

\section{Returning to the origin, with and without residual twists}
\label{sec:return-twists}

The spectrum of the $\Gamma_3$ adjacency matrix also allows us to describe a classical random walk on the braid graph. Here we take $t_a=t_b=1$. Starting at the identity $e$, the probability of returning there after $n$ steps is
\begin{equation}
 p_n(e,e)=\frac{\mu_n}{4^n}
 =\int\left(\frac{E}{4}\right)^n\rho(E)\,dE.
 \label{eq:return-moments}
\end{equation}
The moments $\mu_n$ count closed paths.

\subsection{The spectral edge and the long-time return probability}
\label{sec:return}
A return probability at large $n$ probes the extreme spectral edges, because the factor $E^n$ suppresses the contribution of smaller $|E|$.
 For our operator the dominant edge is positive and occurs at $k=0$, as already discussed in Sec.~\ref{sec:bandlimits}:
\begin{equation}
 E_* = \frac{1+\sqrt{25+16\sqrt{2}}}{2}
      =3.950630993\ldots,
 \qquad r=\frac{E_*}{4}=0.9876577482\ldots.
 \label{eq:return-radius}
\end{equation}
The negative edge has strictly smaller absolute value. A local expansion of the Green function gives
\begin{equation}
 \rho(E,0)\sim B\sqrt{E_*-E},
 \qquad
 \rho(E)\sim C(E_*-E),
 \label{eq:return-edge-laws}
\end{equation}
where $B=2.426360931\ldots$ and $C=1.016750307\ldots$.

Although both densities have the same upper edge $E_*$, their behaviour near this edge differs: the $k=0$ sector density vanishes as a square root, whereas the density averaged over $k$ vanishes linearly.

At fixed $k$, the square root comes from the merging of two solutions of the self-consistency equation. The sector edge decreases as
$E_+(k)=E_*-\alpha k^2+O(k^4)$ near zero. Consequently, at $E=E_*-\delta$, only a window of width proportional to $\sqrt{\delta}$ in $k$ contributes. 

The sector density and the width of the contributing interval both scale as $\sqrt{\delta}$; their combination therefore produces a linear edge in the integrated density.

Equation~\eqref{eq:return-moments} then gives
\begin{equation}
 p_n(e,e)\sim A_0\,r^n n^{-2},
 \qquad A_0=CE_*^2=15.86891541\ldots.
 \label{eq:return-origin-asymptotic}
\end{equation}
The exponent $2$ is consistent with earlier braid random-walk results \cite{NV,V}; their numerical constants depend on the chosen steps.
Here the rate and prefactor follow from the spectral edge of the $a,b$ hopping operator. The prefactors follow from the local expansion of the cubic and endpoint integration of the density.

The exponential factor has a geometrical meaning. Although the graph has four neighbours per vertex, $E_*<4$. This is a consequence of the ``non-amenability" of the graph, inherited from the hyperbolic base \cite{Lyons2000}. A graph is called amenable if one can find increasingly large finite regions whose boundary becomes negligible compared with their volume. Here, the volume is the number of vertices of the graphs in the region, and the boundary counts edges connecting it to the outside. Euclidean lattices are amenable. In contrast, on a regular tree or a regular hyperbolic tiling, the boundary remains a finite fraction of the volume, however large the region: these graphs are non-amenable. For the symmetric random walk considered here, non-amenability produces an exponential suppression of the return probability.

In contrast, on the three-dimensional cubic lattice, for example, return probabilities decay as $n^{-3/2}$ at even times, without an exponential factor. The dimension of the embedding space alone therefore does not determine the return exponent.

Returning to the linear edge behaviour of the density of states given in Eq.~\ref{eq:return-edge-laws}, we note  that this is quite unusual for a graph embedded in a  three-dimensional space. For comparison, consider a Euclidean lattice in dimension $d$, with a non-degenerate quadratic band maximum, $E(\mathbf q)\simeq E_*-\alpha|\mathbf q|^2$, where $\alpha>0$. States within an energy $\delta$ of the upper edge occupy a region of reciprocal space of radius proportional to $\sqrt{\delta}$, and hence of volume proportional to $\delta^{d/2}$. Differentiating this integrated number of states gives
\[
\rho(E)\propto (E_*-E)^{(d-2)/2}.
\]
Thus a linear density near the edge is the usual Euclidean behaviour in four dimensions. Our graph, although embedded in $\mathbb H^2\times\mathbb R$, exhibits the same edge exponent. Here it arises from integrating a square-root sector density over
one Bloch variable near a quadratic maximum of the sector edge.

\subsection{Returning above the starting point}

A weaker requirement is to return to the starting vertex of the projected base, while allowing a residual number of complete twists. The final braid is then $Z^m$ for some integer $m$. Define

\begin{equation}
 p_n(m)=\mathbb P(X_n=Z^m),
 \qquad V_n=\sum_{m\in\mathbb Z}p_n(m).
 \label{eq:return-vertical-definition}
\end{equation}

In the Bloch representation, each hopping acquires the phase $e^{\mathrm{i}k\Delta z}$ associated with its vertical displacement $\Delta z$. Contributions connecting the same projected vertices are added. Along a path, these phases multiply into $e^{\mathrm{i}k(z_{\mathrm{final}}-z_{\mathrm{initial}})}$. For a path returning to the projected origin with $m$ residual twists, the resulting phase is therefore $e^{3\mathrm{i}km}$, and the sector moments satisfy

\begin{equation}
 M_n(k):=\int\left(\frac E4\right)^n\rho(E,k)\,dE
       =\sum_{m\in\mathbb Z}p_n(m)e^{3\mathrm{i}km}.
 \label{eq:return-sector-generating}
\end{equation}

(The probabilities are symmetric in $m$, so the opposite Fourier-sign convention gives the same expression.) Summing over all residual twists amounts to setting $k=0$ , so that
\[
V_n=\int\left(\frac E4\right)^n\rho(E,0)\,dE.
\]

Near the dominant edge, $\rho(E,0)\sim B\sqrt{E_*-E}$, leading to 

\begin{equation}
 V_n=M_n(0)
 \sim A_{\mathrm v}\,r^n n^{-3/2},
 \qquad A_{\mathrm v}=16.88496033\ldots.
 \label{eq:return-vertical-asymptotic}
\end{equation}

The square-root edge thus produces the factor $n^{-3/2}$. Returning to the identity additionally requires averaging over $k$, which supplies the extra factor $n^{-1/2}$. The exponential cost of returning on the hyperbolic base remains.

The prefactor $A_{\mathrm v}$ is determined analytically by the amplitude of the square-root edge of $\rho(E,0)$ and the upper-edge energy $E_*$. 

\subsection{Even and odd twists }

Let $V_n^{\mathrm{even}}$ and $V_n^{\mathrm{odd}}$ denote the sums of $p_n(m)$ over even and odd integers $m$, respectively.
At $k=\pi/3$, the phase of $Z^m$ is $(-1)^m$, hence
\begin{equation}
 V_n^{\mathrm{even}}=\frac{M_n(0)+M_n(\pi/3)}{2},
 \qquad
 V_n^{\mathrm{odd}}=\frac{M_n(0)-M_n(\pi/3)}{2}.
 \label{eq:return-parity-exact}
\end{equation}
Thus the two exceptional Bloch sectors resolve the parity of the residual twist exactly, at every time $n$.

At $k=\pi/3$, the bridge hopping vanishes. The triangle operator has levels $-2$ and $1$, with local spectral weights $1/3$ and $2/3$.
Therefore
\begin{equation}
 M_n(\pi/3)=\frac13\left(-\frac12\right)^n
          +\frac23\left(\frac14\right)^n.
 \label{eq:return-parity-difference}
\end{equation}
This difference decays exponentially faster than $M_n(0)$. Consequently,
\begin{equation}
 V_n^{\mathrm{even}}\sim V_n^{\mathrm{odd}}
 \sim\frac{A_{\mathrm v}}2\,r^n n^{-3/2}.
 \label{eq:return-parity-asymptotic}
\end{equation}
Even and odd numbers of residual twists become equally likely conditional on returning to the projected origin. 

If, as discussed in Sec.~\ref{sec:closures}, two full twists are identified with the identity, returning to the identity means ending at any $Z^{2m}$ in the original graph, and therefore has probability $V_n^{\mathrm{even}}$.  The walk itself has not been modified; the set of endpoints counted as a return has been enlarged. Its probability is larger than the return probability in $B_3$ by a factor asymptotic to
\begin{equation}
 \frac{V_n^{\mathrm{even}}}{p_n(e,e)}
 \sim\frac{A_{\mathrm v}}{2A_0}\sqrt n
 =0.532\ldots\sqrt n.
 \label{eq:return-belt-gain}
\end{equation}
The walker must still find its original position on the base, but no longer its precise vertical position: any even residual twist is accepted.

\section{Rate of escape and vertical diffusion}
\label{sec:drift}

\subsection{Definitions and elementary examples}

Let $X_n$ denote the position after $n$ steps of a discrete-time random
walk starting at a vertex $o$, and let $d_{\mathrm{gr}}$ be graph distance,
with every edge assigned unit length. The rate of escape, also called the
\emph{drift}, reads
\begin{equation}
 \ell_{\mathrm{gr}}=\lim_{n\to\infty}\frac{d_{\mathrm{gr}}(o,X_n)}{n}.
 \label{eq:drift-definition}
\end{equation}

Let $\mathbb E_o$ denote expectation over random walks
starting at $o$: it is the average weighted by the probability
of each outcome. In particular,
\[
\mathbb E_o[d_{\mathrm{gr}}(o,X_n)]
=\sum_x d_{\mathrm{gr}}(o,x)\,
\mathbb P_o(X_n=x),
\]
where the sum runs over all vertices of the graph. The drift now reads:

\begin{equation}
 \ell_{\mathrm{gr}}=\lim_{n\to\infty}
 \frac{\mathbb E_o[d_{\mathrm{gr}}(o,X_n)]}{n}.
\end{equation}

The metric and the unit of time are part of this definition: here the speed
is measured in edges per step.
General background can be found in Ref.~\cite{LyonsPeres2016}.

A vanishing drift does not imply that the distance remains bounded.
For example, a diffusive walk has a typical distance of order $\sqrt n$,
and hence zero drift. Recurrence, meaning infinitely many returns with probability one, must also be distinguished from drift.
A transient walk visits its starting point only finitely many times,
but its drift can still vanish.

On an infinite regular tree of degree $c\geq2$, every vertex other than
$o$ has one neighbour closer to $o$ and $c-1$ neighbours farther away.
For the simple random walk the conditional mean radial increment is
therefore
\begin{equation}
 \frac{c-1}{c}-\frac1c=\frac{c-2}{c},
 \qquad
 \ell_{\mathrm{tree}}=\frac{c-2}{c}.
 \label{eq:tree-drift}
\end{equation}
The special increment at the root has zero asymptotic frequency and does
not change the speed. For $c>2$ the walk escapes linearly; for $c=2$ the
tree is the infinite chain and the speed is zero.

This is also the case for a symmetric nearest-neighbour walk on $\mathbb Z^d$, 
where the typical distance is of order $\sqrt n$. Notice however that  the square
lattice is recurrent whereas the cubic lattice is transient, although
both have zero drift.

\subsection{Drift for random walks on hyperbolic tessellations}

Consider the vertex graph of a regular tessellation $\{p,q\}$ of the
hyperbolic plane: its faces are $p$-gons and every vertex has degree $q$,
with $1/p+1/q<1/2$. For its simple random walk,
\begin{equation}
 \frac{d_{\mathrm{gr}}(o,X_n)}n\longrightarrow\ell_{p,q}>0
 \label{eq:hyperbolic-drift}
\end{equation}

This is a consequence of the nonamenability of these graphs, a property defined in Sec.~\ref{sec:return}.

The change in distance during a single step has a simple
local interpretation. If $x$ is at distance $r$ from the
origin, each of its neighbours is at distance $r-1$, $r$,
or $r+1$. Let their numbers be $N_-(x)$, $N_0(x)$,
and $N_+(x)$, respectively. For the simple random walk
on a graph of degree $q$,
\[
\mathbb E\!\left[
d_{\mathrm{gr}}(o,X_{n+1})-d_{\mathrm{gr}}(o,X_n)
\,\middle|\,X_n=x\right]
=\frac{N_+(x)-N_-(x)}q.
\]
On a tree, every vertex other than the origin has exactly
one neighbour closer to the origin and $q-1$ farther away.
On a graph with cycles, these numbers can vary from vertex
to vertex. Determining the long-time speed therefore
requires knowing how often the walk visits each type
of local configuration; counting vertices in successive
distance shells alone does not provide this information.

The strictly positive speed is a standard consequence of
non-amenability for the simple random walk on these regular
hyperbolic tessellations. By contrast, the upper bound follows
from the elementary local counting above. Thus
\[
0<\ell_{p,q}\leq\frac{q-2}{q}.
\]
The regular tree of the same degree attains the upper bound.

\subsection{Exact vertical drift in $\Gamma_3$}

The vertical displacement can be calculated directly from
the elementary steps. The generators $a$ and $b$ increase
the height by $3/2$ and $1$, respectively, while their
inverses produce the opposite displacements.
Let
\[
p_a=\mathbb P(a)=\mathbb P(a^{-1}),\qquad
p_b=\mathbb P(b)=\mathbb P(b^{-1}),
\qquad 2p_a+2p_b=1.
\]
For the walk defined by the hopping weights,
\[
p_a=\frac{t_a}{2(t_a+t_b)},\qquad
p_b=\frac{t_b}{2(t_a+t_b)}.
\]

The height after $n$ steps is the sum of independent
increments. Each increment has zero mean, so the signed
vertical drift vanishes:
\[
\ell_z=\lim_{n\to\infty}\frac{\mathbb E_o[z_n]}{n}=0.
\]

The vanishing mean is not merely a cancellation between
walks moving upwards and downwards. By the law of large
numbers, the independent, zero-mean vertical increments
also imply
\[
\frac{z_n}{n}\longrightarrow0
\quad\text{with probability one}.
\]
Thus, along almost every individual walk, the vertical
displacement grows more slowly than the number of steps.
The distance from the origin measured along the graph,
however, grows linearly: the walker escapes without
developing a persistent vertical velocity.

The vertical spreading is nevertheless nonzero:
\[
\operatorname{Var}(z_n)
=n\left(\frac92p_a+2p_b\right)
=n\,\frac{\frac94t_a+t_b}{t_a+t_b}.
\]
In particular, for $t_a=t_b$, this variance is $13n/8$.
The typical vertical displacement therefore grows as
$\sqrt n$, rather than $n$.

The vertical distribution can be described by its
characteristic function, namely the Fourier transform
of the height probabilities:
\[
\chi_n(u)=\mathbb E_o[e^{\mathrm i u z_n}]
=\sum_h \mathbb P_o(z_n=h)e^{\mathrm i u h}.
\]
Here the sum runs over all accessible heights, and $u$
is the Fourier variable conjugate to height.

For a single step, the four possible vertical increments
give
\[
\chi_1(u)
=p_a e^{3\mathrm i u/2}+p_a e^{-3\mathrm i u/2}
+p_b e^{\mathrm i u}+p_b e^{-\mathrm i u}
=2p_a\cos\left(\frac{3u}{2}\right)+2p_b\cos u.
\]
After $n$ steps, the height is the sum of the increments.
The exponential of this sum is the product of their
exponentials. Since successive steps are independent,
the expectation of this product factorizes, yielding
\[
\chi_n(u)=
\left[
2p_a\cos\left(\frac{3u}{2}\right)+2p_b\cos u
\right]^n.
\]
Expanding this expression in exponentials, the coefficient
of $e^{\mathrm i u h}$ gives the probability of height $h$.
Thus the characteristic function determines the complete
vertical distribution.

These probabilities include every endpoint at a given
height, irrespective of its position on the projected
base. They therefore differ from the probabilities
$p_n(m)$ considered above, which count only endpoints
$Z^m$ above the starting vertex.

\subsection{Full drift in $\Gamma_3$}

For the simple symmetric walk on $B_3$, consider all $M=4^n$ sequences of $n$ elementary steps, including backtracking. These sequences are equally probable. Let $d_i(n)$ be the shortest graph distance to the endpoint of sequence $i$, and let $f_i(n)$ be the shortest distance to its projection on the base. Then

\begin{equation}
    \ell_{B_3}
    =\lim_{n\to\infty}\frac{1}{nM}
      \sum_{i=1}^{M}d_i(n).
\end{equation}

Projection can only shorten distances. Conversely, we can reach the actual endpoint by lifting a shortest path on the base and then adding a vertical correction. If $v_i(n)$ denotes the length of this correction, then
\begin{equation}
    f_i(n)\leq d_i(n)\leq f_i(n)+v_i(n).
\end{equation}

Choose a shortest path on the base from the origin to the projection of $X_n$. Each $\bar a$ step can be realized in $\Gamma_3$ by either $a$ or $a^{-1}$. Choosing these signs appropriately gives a path of the same length ending at a vertex $Y$ above the same base vertex as $X_n$, with height $|h(Y)|\leq3/2$. A final central translation then connects $Y$ to $X_n$.
Since two $a$ steps produce one full twist of height three, the required correction satisfies
\[
v_i(n)\leq \frac23|z_n|+1.
\]
The vertical fluctuations obey
$\mathbb E_o[|z_n|]=O(\sqrt n)$, so the mean correction
is sublinear, yielding

\begin{equation}
    \frac{1}{nM}\sum_{i=1}^{M}v_i(n)\longrightarrow0.
\end{equation}
Averaging the distance bounds and dividing by $n$ therefore gives
\begin{equation}
    \ell_{B_3}=\ell_{\mathrm{base}}.
\end{equation}

For the projected walk, the order-three generator and its inverse each have probability $1/4$, whereas the order-two generator has probability $1/2$, since the two vertical orientations have the same projection. The explicit drift formulas of Mairesse and Math\'eus~\cite{MMfree} therefore give
\begin{equation}
    \ell_{\mathcal{H}_3}=\frac17.
\end{equation}
Together with the preceding argument, this yields
$\ell_{B_3}=1/7$, measured in graph edges per step.

\section{Quantum return probability}
\label{sec:quantum-return}

We now consider quantum evolution on the graph. With uniform hopping amplitude set to unity and $\hbar=1$, the wave function satisfies the time-dependent Schr\"odinger equation
\[
\mathrm{i}\frac{d\psi_x(t)}{dt}
=\sum_y H_{xy}\psi_y(t)
=\sum_{y\sim x}\psi_y(t),
\]
where $H$ is the adjacency matrix of the graph and $y\sim x$ denotes neighbouring vertices.

 The complex amplitude $\psi_x(t)$ determines the probability $|\psi_x(t)|^2$ of finding the particle at $x$. The evolution preserves the total probability $\sum_x|\psi_x(t)|^2=1$.

Starting from a state localized at a vertex $o$, $|\psi(0)\rangle=|o\rangle$, the solution is
\[
|\psi(t)\rangle=e^{-\mathrm{i}Ht}|o\rangle.
\]
Unlike a classical random walk, quantum evolution adds complex amplitudes before taking their squared modulus, allowing interference between paths. Each energy component evolves with a phase $e^{-\mathrm{i}Et}$. The return amplitude is therefore obtained by summing these phases, weighted by the local density of states:

\begin{equation}
A_o(t)=\langle o|e^{-\mathrm{i}Ht}|o\rangle
      =\int \rho(E)e^{-\mathrm{i}Et}\,dE,
\qquad
P_o(t)=|A_o(t)|^2.
\label{eq:quantum-return}
\end{equation}

The local density of states, normalized to one, is the same at every vertex and coincides with the density of states per vertex.  At long times, the smooth parts largely cancel. Spectral singularities can leave more slowly decaying contributions and thereby determine the leading return law. 

To analyse the long-time return, we isolate the contributions of the logarithmic singularities described in Sec.~\ref{sec:full density}. Near each singular energy $E_s$, the density behaves as
$\rho(E)\simeq-C_s\log|E-E_s|$. We write $\varepsilon=E-E_s$ and introduce a smooth cutoff $\chi(\varepsilon)$, equal to one near zero and vanishing outside a small neighbourhood. The corresponding return amplitude is
\[
A_s(t)=-C_s e^{-\mathrm i E_s t}
\int_{\mathbb R}
\chi(\varepsilon)\log|\varepsilon|\,
e^{-\mathrm i\varepsilon t}\,d\varepsilon.
\]
The Fourier transform of a logarithmic singularity has the large-time behaviour with a leading term \(-\pi/t\); the remaining contribution decays faster than \(1/t\). The singularity thus determines both a $1/t$ decay and an oscillation frequency set by its energy $E_s$.

This leads to a $t^{-2}$ long-time decay of the return probability. The three logarithmic singularities suggest the following
asymptotic prediction for the return amplitude and probability,

\begin{equation}
 \mathcal A_o(t)\simeq\frac{1}{\pi t}
 \left[\frac12e^{3it}+\frac{\sqrt{2}}3e^{2it}+e^{-it}\right].
 \label{eq:quantum-return-amplitude}
\end{equation}

 This prediction assumes that the remaining spectral density, after subtraction of the logarithmic terms, contributes $o(t^{-1})$ to the amplitude. The numerical comparison below supports this assumption.

The corresponding return  probability  is
\begin{equation}
 P_o(t)\simeq\frac{1}{\pi^2t^2}
 \left[\frac{53}{36}+\frac{\sqrt{2}}3\cos t
 +\frac{2\sqrt{2}}3\cos(3t)+\cos(4t)\right].
 \label{eq:quantum-return-asymptotic}
\end{equation}
The return thus has a $t^{-2}$ scale with persistent oscillations. Their frequencies are the energy differences between the three singularities. In particular, $t^2P_o(t)$ need not approach a constant: its predicted leading profile is periodic with period $2\pi$, with period average $53/(36\pi^2)\simeq0.14917$. For hopping amplitude $J$, the dimensionless time used here is $Jt/\hbar$.

\begin{figure}[!htbp]
 \centering
 \includegraphics[width=\linewidth]{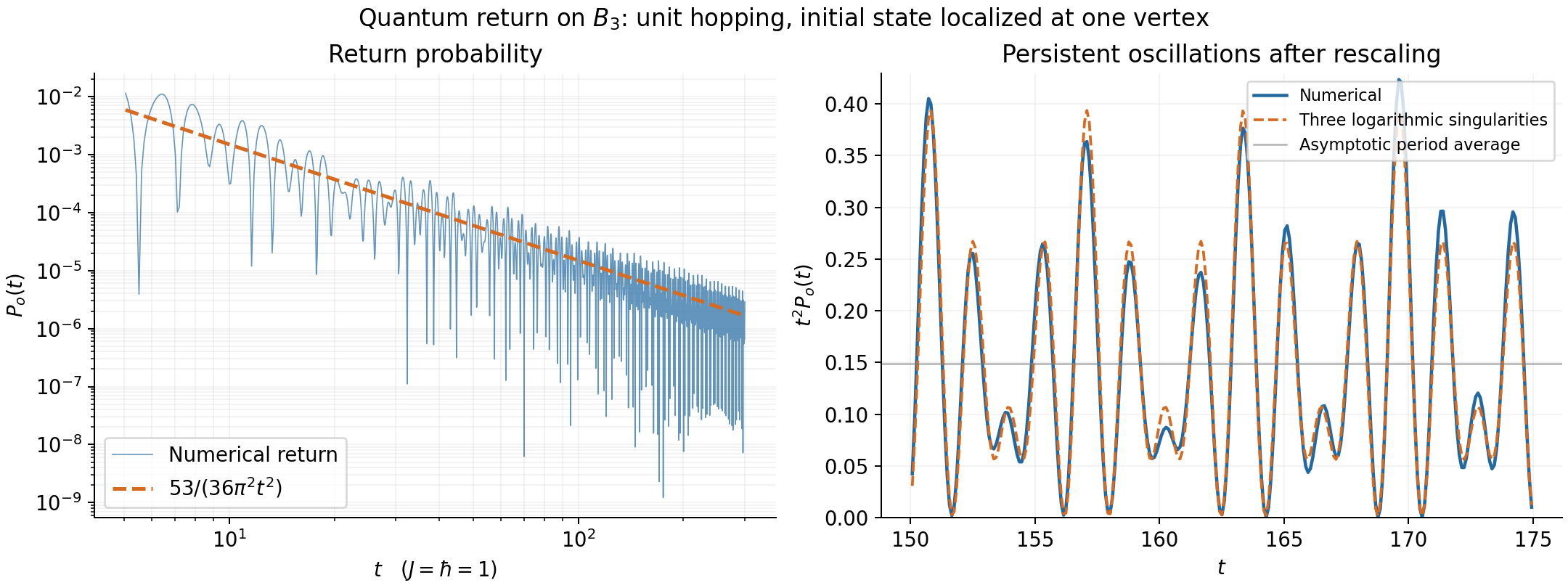}
 \caption{Quantum return probability on the $B_3$ graph,
 with unit hopping and $\hbar=1$, starting from a single vertex.
 Left: numerical return probability (blue) and the reference
 $53/(36\pi^2t^2)$ (orange dashed), representing the period-averaged
 leading asymptotic profile.
 Right: rescaled numerical probability $t^2P_o(t)$ and the oscillatory
 prediction from Eq.~\eqref{eq:quantum-return-asymptotic} (orange dashed).
 The horizontal line marks the predicted period average.
 }
 \label{fig:quantum-return}
\end{figure}

Figure~\ref{fig:quantum-return} compares this prediction with a numerical Fourier transform of the density obtained from the self-consistency calculation. The Fourier integral is evaluated using the unbroadened density of states. The known logarithmic singularities are subtracted and their Fourier contributions evaluated separately, leaving a less singular remainder for numerical integration.
The decay and the oscillation pattern agree, with visible finite-time corrections. On the interval $150<t<300$, the numerical mean of $t^2P_o(t)$ is approximately $0.1491$.

\section{Closing the braid Cayley graph}
\label{sec:closures}

\subsection{Boundary conditions}

For a Euclidean lattice, a finite sample can be obtained by retaining a bounded region and removing the bonds connecting it to the outside. These open boundary conditions (OBC) introduce edges or surfaces, which may support states absent from the infinite lattice. Periodic boundary conditions (PBC) instead identify opposite sides of the sample and restore the missing connections, eliminating the boundary and restricting Bloch momenta to a discrete set. In the limit of large samples, both constructions are expected to share the same bulk density of states, although their boundary properties differ.

For a two-dimensional Euclidean lattice, identifying opposite sides of a parallelogram produces a torus. A similar construction is possible for suitable finite patches of a hyperbolic tiling, with boundary edges identified so that the local connectivity is preserved. The resulting closed orientable surface has genus \(g\geq2\), rather than genus one as for the torus. For a given regular hyperbolic tiling, larger closed samples require increasing genus: their size grows by adding handles, while retaining the same local geometry. This increasing number of handles makes the spectral properties of the infinite hyperbolic tiling more difficult to recover. In terms of  spectral moments, only those corresponding to closed paths shorter than the systole are correct, and this size grows slowly with the number of sites in the PBC sample~\cite{MV23}.

For a Cayley graph, periodic identifications can be expressed directly in terms of the group. One imposes additional relations, identifying vertices whose group elements become equivalent under these relations. The generators still define the allowed steps, but some paths that were open in the original graph now close. If the resulting quotient group is finite, this produces a finite Cayley graph, analogous to a periodic sample. For example, imposing \(a^{L_x}=b^{L_y}=e\) on the square-lattice group \(\mathbb Z^2=\langle a,b\mid ab=ba\rangle\) gives a periodic \(L_x\times L_y\) lattice on a torus. 

$\Gamma_3$ is embedded in $\mathbb{H}^2 \times \mathbb{R}$, which makes the closure question even more diverse. Several closures will be considered here. They identify vertices by different rules and therefore define different spectral problems. We distinguish closing the central (periodic) direction, closing a chosen path on the base, and identifying words through a finite matrix representation.

In the next section, we focus on a particular case in which braids differing by a double twist are identified. Other cases are discussed in Appendix~\ref{app:other closures}.

\begin{figure}[h]
\centering
\includegraphics[width=0.8\linewidth]{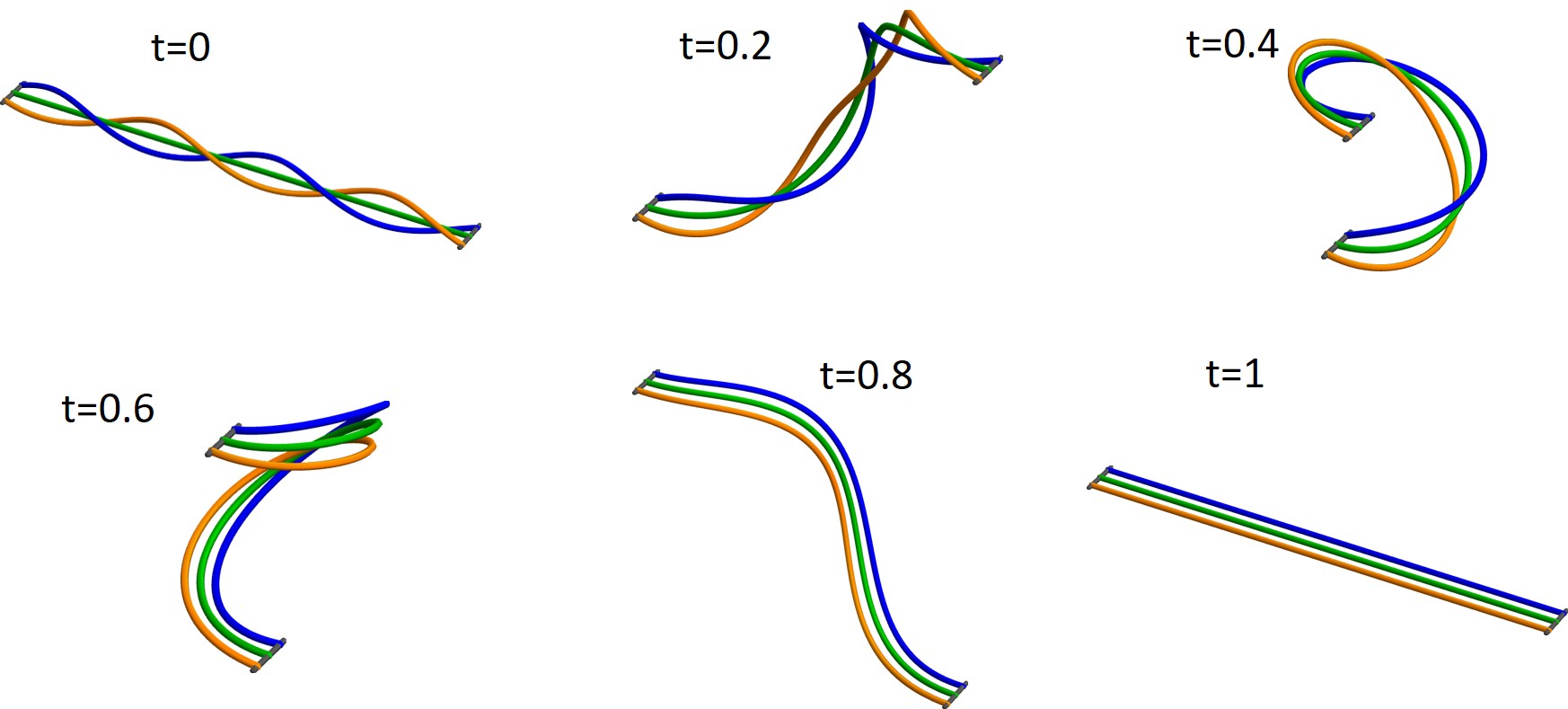}
\caption{Illustration of the belt trick in $\mathbb{R}^3$ with three strands. A global $4 \pi$ rotation  can be undone by a continuous deformation, illustrating a well known property of the group $\mathrm{SO}(3)$. The transformation cannot be realized as a product of $B_3$ generators.}
\label{fig:belt_trick}
\end{figure}

\subsection{Double twists, belt-trick and $SL(2,\mathbb{Z})$}
\label{sec:double twist}

Recall the general presentation of the braid group $B_3$,
$$
 B_3=\langle a,b\mid a^2=b^3\rangle,
 \qquad Z=a^2=b^3,
 \qquad \sigma_1=b^{-1}a.
$$
The element $Z=a^2=b^3$ represents a full twist of the three strands. Its integer powers generate the centre $\langle Z\rangle=\{Z^m:m\in\mathbb Z\}$ of $B_3$.

The quotient by the centre provides the projected graph used throughout this work. To retain the full spectral information of $B_3$, however, we keep track of the vertical translations through the Bloch momentum $k$. So far, $k$ has been treated as a continuous variable in the Brillouin zone. Imposing $Z^L=e$ instead restricts it to a discrete set satisfying
$e^{3ikL}=1$.

Let us now add the relation $Z^2=e$, which identifies two full twists with the identity, leading  to the quotient group
$$
B_3/\langle Z^2\rangle \simeq \mathrm{SL}(2,\mathbb Z).
$$

Such an identification is naturally suggested by the property of the rotation group $SO(3)$, nicely illustrated by the Dirac belt trick~\cite{feynman1965} (see Fig.~\ref{fig:belt_trick}). The identification with $ \mathrm{SL}(2,\mathbb Z)$ is classical; 
its interpretation in terms of three-strand braids modulo double twists, together with the analogy with spinorial behaviour, is for instance discussed explicitly in Ref.~\cite{Baez233}.

\begin{figure}[!h]
\centering
\includegraphics[width=0.8\linewidth]{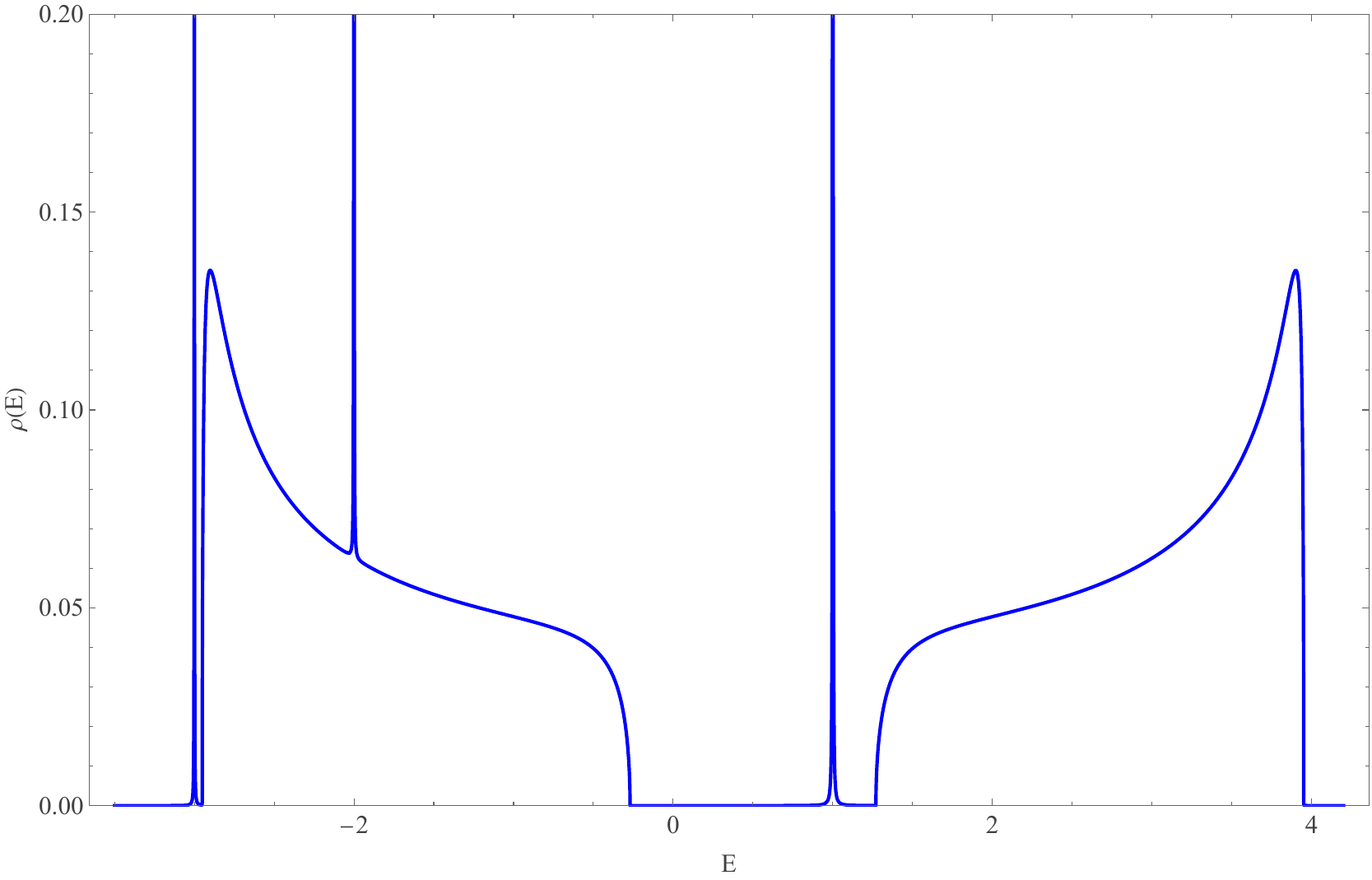}
\caption{Spectrum of the adjacency matrix of the quotient graph  obtained by identifying global $4\pi$ rotations with the identity. This corresponds to   $\mathrm{SL}(2,\mathbb{Z})$. The spectrum consists of two continuous bands and three discrete levels.}
\label{fig:sl2z spectrum}
\end{figure}

\subsubsection {Spectrum of the adjacency matrix}

In the above analysis of the $\Gamma_3$ spectrum (see Sec.\ref{sec:spectrum}), we found logarithmic singularities, resulting from integrating over $k$ close to discrete levels, which were shown to play an important role in the dynamical properties (in both the classical and  quantum cases). In the present case, the closure retains only the two Bloch sectors $k=0$ and $k=\pi/3$. The normalized density of states is therefore

\begin{equation}
\rho_{\mathrm{SL}(2,\mathbb Z)}(E)
=\frac12\bigl[\rho(E,0)+\rho(E,\pi/3)\bigr],
\label{sl2zspectrum}
\end{equation}
including the discrete contributions in both sectors. The logarithmic divergences produced by the continuous Bloch
average are consequently absent. The spectrum shows two continuous bands, two discrete levels outside these bands and one level within a band (see Fig.\ref{fig:sl2z spectrum}).

More precisely, for $t_a=t_b=1$, the level $E=-2$ of the $k=\pi/3$ sector lies inside a continuous band of the $k=0$ sector, while remaining exactly decoupled from it by the central translation symmetry. The levels $E=1$ and $E=-3$ lie, respectively, in the gap and below the continuous bands. 

Table~\ref{tab:sl2z-moments} displays the first 16 moments of the $SL(2,\mathbb{Z})$ spectrum, which can be compared with the full $\Gamma3$ case, as given in Appendix~\ref{app:analytic}.

\begin{table}[htbp]
\centering
\begin{tabular}{r r @{\qquad\qquad} r r}
\hline
$n$ & $\mu_n$ & $n$ & $\mu_n$ \\
\hline
1 & 0    &  9 & 6852 \\
2 & 4    & 10 & 39814 \\
3 & 0    & 11 & 103620 \\
4 & 30   & 12 & 509462 \\
5 & 20   & 13 & 1522404 \\
6 & 294  & 14 & 6774534 \\
7 & 420  & 15 & 22110500 \\
8 & 3286 & 16 & 92600662 \\
\hline
\end{tabular}
\caption{Exact moments of the density of states for the
Cayley graph of $\mathrm{SL}(2,\mathbb Z)$, with generators
$a^{\pm1},b^{\pm1}$ and $t_a=t_b=1$.
The density is normalized to $\mu_0=1$.}
\label{tab:sl2z-moments}
\end{table}

\subsubsection{Quantum return after identifying double twists}
\label{sec:sl2z-quantum-return}

The central closure $Z^2=e$, which gives $\mathrm{SL}(2,\mathbb Z)$,
provides a simple contrast with the quantum return on $B_3$.
The continuous Bloch average is replaced by the equally weighted
sectors $k=0$ and $k=\pi/3$. For $t_a=t_b=1$, the resulting density
contains three point levels at $E=-3,-2,1$, with respective weights
$1/12$, $1/6$, and $5/12$, together with continuous bands of total
weight $1/3$. We use $\hbar=1$ and denote time by $\tau$.

\begin{figure}[htbp]
 \centering
 \includegraphics[width=\linewidth]{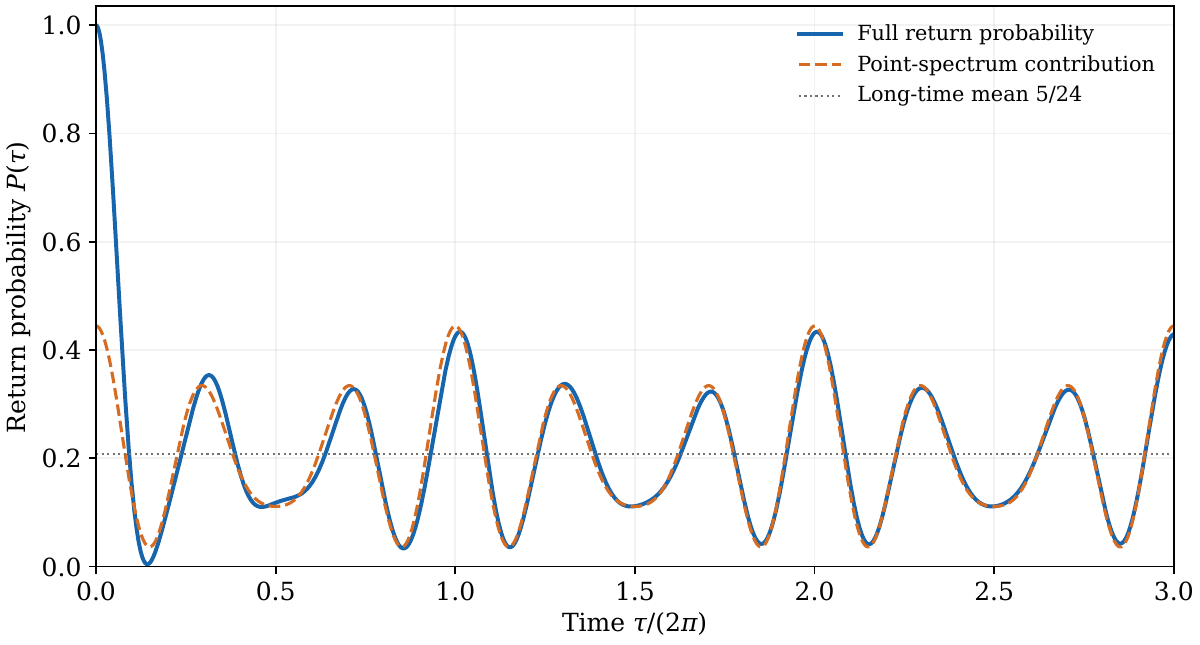}
 \caption{Quantum return probability on the Cayley graph of
 $\mathrm{SL}(2,\mathbb Z)$ with generators $a^{\pm1},b^{\pm1}$ and
 $t_a=t_b=1$. The solid curve includes both the continuous bands
 and the point levels. The dashed curve is the modulus squared
 of the point-spectrum amplitude alone, namely the periodic part
 of Eq.~\eqref{eq:sl2z-return-asymptotic}. The dotted line marks
 the long-time average $5/24$. The horizontal axis shows three
 periods of the point-spectrum contribution.}
 \label{fig:sl2z-quantum-return}
\end{figure}

For a state initially localized at a vertex, the return amplitude is
\begin{equation}
 \mathcal A(\tau)=
 \frac{e^{3\mathrm i\tau}+2e^{2\mathrm i\tau}
       +5e^{-\mathrm i\tau}}{12}
 +\mathcal A_{\mathrm c}(\tau),
 \qquad
 \mathcal A_{\mathrm c}(\tau)=\frac12
 \int_{\mathrm{bands}}\rho_{\mathrm c}(E,0)
 e^{-\mathrm iE\tau}\,dE,
 \label{eq:sl2z-return-amplitude}
\end{equation}
where $\rho_{\mathrm c}(E,0)$ is the continuous part of the $k=0$
sector density. Its square-root band edges give
$\mathcal A_{\mathrm c}(\tau)=O(\tau^{-3/2})$.
By contrast, each point level contributes an oscillation of constant
amplitude. Consequently, the return probability obeys
\begin{equation}
 P(\tau)=\frac{5}{24}+\frac{\cos\tau}{36}
 +\frac{5\cos(3\tau)}{36}+\frac{5\cos(4\tau)}{72}
 +O(\tau^{-3/2}).
 \label{eq:sl2z-return-asymptotic}
\end{equation}
The frequencies are the energy differences between the three point
levels. The probability therefore approaches a periodic function,
rather than decaying to zero as on $B_3$. Its long-time average is
$5/24$, and $P(2\pi n)\to4/9$ as $n\to\infty$.
Figure~\ref{fig:sl2z-quantum-return} compares the full probability
with the point-spectrum contribution over three periods of the
latter. The continuous bands produce the initial transient and
decaying corrections to the persistent oscillations; the full
probability is not exactly periodic.

\section{Conclusion}

We have computed the density of states of the Cayley graph of
$B_3$ associated with the symmetric generating set
$\{a,a^{-1},b,b^{-1}\}$, where $a^2=b^3$.
The periodic vertical direction of its embedding in
$\mathbb H^2\times\mathbb R$ allows a Bloch decomposition into
operators on a tree of triangles. An exact local Green-function
recursion reduces each sector to a cubic self-consistency
equation. Averaging over the vertical quasi-momentum gives the
full density of states, for which a representation in terms of
Lauricella functions is also obtained. The spectral calculation
is checked against independently enumerated moments through
order sixteen.

The exceptional Bloch sectors clarify the origin of the
logarithmic divergences at $E=-3,-2,1$.
Their discrete levels carry no finite weight on their own in
the Bloch average. Instead, the divergences arise from the
concentration of spectral weight in neighbouring sectors.
The linear behaviour at the upper edge has a different origin:
it results from averaging a square-root sector edge near a
quadratic maximum of the band boundary.

These spectral features distinguish classical and quantum
return. For the symmetric classical walk, the upper edge gives
an exponentially suppressed return probability with an
$n^{-2}$ prefactor. Allowing any residual central twist changes
this prefactor to $n^{-3/2}$. 

Quantum return instead probes the internal logarithmic singularities, which predict a leading $t^{-2}$ decay of the return probability,
with oscillations determined by their energy separations.

Identifying two full twists with the identity produces the
classical quotient $\mathrm{SL}(2,\mathbb Z)$ and retains only
two Bloch sectors. The logarithmic divergences are replaced by
point levels coexisting with continuous bands, including an
eigenvalue embedded in the continuum of the other symmetry
sector. These point levels produce persistent quantum-return
oscillations. The additional graphs considered in Appendix~F
illustrate how changing the helices or their connecting links
modifies the spectral singularities.

Another natural direction would be to consider the standard Artin
generators instead of the generators $a,b$ used here. The central
Bloch decomposition would still apply, but the projected graph
and the hopping operator would change. In particular, the Artin
Cayley graph is bipartite, implying a symmetric density of states
and vanishing odd moments. Comparing the two spectral problems
could help distinguish the features associated with the central
extension from those depending on the choice of generators,
especially the internal singularities and their consequences
for quantum return dynamics.

More generally, this work suggests studying other graphs that are
periodic along the $\mathbb R$ direction in
$\mathbb H^2\times\mathbb R$. When their projection onto
$\mathbb H^2$ has a tree-like structure, the same combination of
Bloch decomposition and recursive Green functions may provide
access to their spectra. Comparing such examples could help
clarify how the geometry of the base and the vertical
connectivity determine spectral gaps, singularities, and
long-time return dynamics.

A further direction is to extend the central Bloch decomposition
to braid groups with more strands. For every $n\geq3$, the full
twist generates an infinite cyclic centre, allowing hopping
operators on $B_n$ to be decomposed into sectors labelled by
a single quasi-momentum. The main challenge then lies in the
structure of the quotient by the centre: already for $B_4$,
it is substantially more complex than the tree of triangles
encountered here.

\section*{Acknowledgements}

The author would like to thank Julien Brémont for early discussions on the $B_3$ group.

During the preparation of this manuscript, the author used ChatGPT(OpenAI) to assist for analytical calculations, code optimization and language editing. The author reviewed, validated and critically assessed all AI-assisted outputs and take full responsibility for the content of the manuscript.

\appendix

\section{Graphs embedded in \texorpdfstring{$\mathbb H^2\times\mathbb R$}
{H2 x R}}
\label{app:geometry}

The product space $\mathbb H^2\times\mathbb R$ is one of
Thurston's eight homogeneous three-dimensional geometries
\cite{Scott83}. It provides a natural setting for studying regular
graphs and cellular tessellations combining a hyperbolic base
with a periodic vertical direction. A simple example is obtained
by stacking identical copies of a regular hyperbolic tessellation
$\{p,q\}$ and joining corresponding vertices in successive layers.
Each polygon then generates a prism, and adjacent prisms share
complete faces. Explicit constructions with square bases
$\{4,q\}$, $q\geq5$, are described by N\'emeth \cite{Nemeth}.
Related prism constructions and discrete symmetry groups are
studied by Szirmai \cite{SzirmaiH2R}.

Motivated by the present study of $B_3$, we are particularly
interested in graphs whose vertical projection has a regular or
semiregular structure in $\mathbb H^2$. Such graphs need not be
simple stacks: their edges may connect different heights,
producing helicoidal paths. Nor does an embedded graph
necessarily define the edge skeleton of a three-dimensional
tessellation; identifying faces and space-filling cells is a
separate geometrical question.

Two classes of projected graphs are useful to distinguish.
In the first, the projection is the skeleton of a regular
tessellation $\{p,q\}$, or of a semiregular tessellation with a
repeated arrangement of polygons around its vertices.
These graphs contain circuits connecting neighbouring polygons.
In the second, the projection is a tree, or a tree of finite
clusters, such as the tree of triangles associated with
$B_3/\langle Z\rangle$ \cite{NV}.
The clusters may contain internal circuits, but contracting
them leaves a tree. This distinction matters for spectral
calculations: removing an inter-cluster edge separates
independent branches, allowing an exact recursive calculation
of the local Green function by the method used here.
In a vertical Bloch sector, the same recursion remains applicable
with $k$-dependent hopping amplitudes. The full density of
states is then obtained by averaging over $k$.
For projected tessellations with additional inter-cluster
circuits, this branch separation generally fails and further
methods are required.

These observations suggest a broader family of spectral problems
in $\mathbb H^2\times\mathbb R$, organized by the projected graph
and the vertical displacements assigned to its edges.
We do not attempt a classification here, but give two additional examples in Appendix~\ref{app:further-graphs}.

\section{Spectral bounds and sufficient conditions for gaps}
\label{app:ducastelle-bounds}

The gaps of the Bloch-sector operator can be bounded without solving
its Green-function equation. We use the scalar-product method
presented by Ducastelle \cite{Ducastelle1974}: split the Hamiltonian
into two Hermitian operators whose spectra are known, and compare
the norms of the two sides of the eigenvalue equation.
This argument does not require real hopping amplitudes and therefore
applies to our phase-dependent triangle blocks.

\subsection{Triangle levels and bridge hopping}

At fixed $k$, write
\[
H(k)=H_{\mathrm{tri}}(k)+H_{\mathrm{br}}(k).
\]
The first term is the direct sum of the triangle blocks. Their three
levels are
\begin{equation}
\left\{2t_b\cos\left(k+\frac{2\pi j}{3}\right):j=0,1,2\right\},
\label{eq:lftw-levels}
\end{equation}
which we denote in increasing order by
$\lambda_1(k)\leq\lambda_2(k)\leq\lambda_3(k)$.
The bridge amplitude is
\begin{equation}
w(k)=2t_a\cos(3k/2),\qquad
-\pi/3\leq k\leq\pi/3,
\label{eq:lftw-local}
\end{equation}
with $t_a,t_b>0$.
Every vertex belongs to exactly one bridge. Applying the bridge
operator twice therefore returns to the initial vertex with
amplitude $w(k)^2$, giving
\begin{equation}
H_{\mathrm{br}}(k)^2=w(k)^2 I,
\qquad
\|H_{\mathrm{br}}(k)\psi\|=|w(k)|\,\|\psi\|.
\label{eq:lftw-matching}
\end{equation}

Here $\|\psi\|^2=\sum_x|\psi_x|^2$ is the squared norm
of the state. The operator norm of $A$ is defined by
\[
\|A\|=\sup_{\|\psi\|=1}\|A\psi\|,
\]
and measures the largest factor by which $A$ can increase
the norm of a state. For a Hermitian operator, it equals
the largest absolute value in its spectrum.
In particular, the bridge operator satisfies
$\|H_{\mathrm{br}}(k)\|=|w(k)|$.

\subsection{A single argument for two spectral constraints}

For a normalized eigenstate at energy $E$,
\[
(E-H_{\mathrm{tri}})\psi=H_{\mathrm{br}}\psi,
\qquad
\|(E-H_{\mathrm{tri}})\psi\|=|w|.
\]
Resolving $\psi$ into triangle modes shows that the squared norm
on the left is a weighted average of $(E-\lambda_j)^2$.
It must therefore lie between their smallest and largest values.
Consequently, every spectral energy satisfies
\begin{equation}
\min_j|E-\lambda_j(k)|\leq |w(k)|
\leq\max_j|E-\lambda_j(k)|.
\label{eq:ducastelle-two-constraints}
\end{equation}
These inequalities also hold for the continuous part of the spectrum.
In the following we suppress the argument $k$ where no ambiguity arises.

The first inequality means that $E$ must be within $|w|$ of at least
one triangle level:
\begin{equation}
\operatorname{Sp}H(k)\subseteq
\bigcup_{j=1}^{3}[\lambda_j-|w|,\lambda_j+|w|].
\label{eq:lftw-first-bound}
\end{equation}
Whenever $\lambda_{j+1}-\lambda_j>2|w|$, the open interval
\begin{equation}
\mathcal I_j(k)=(\lambda_j+|w|,\lambda_{j+1}-|w|)
\label{eq:lftw-first-gap}
\end{equation}
is thus free of spectrum.

The second inequality excludes energies lying closer than $|w|$
to all three triangle levels:
\begin{equation}
E\notin\bigcap_{j=1}^{3}
(\lambda_j-|w|,\lambda_j+|w|).
\label{eq:lftw-second-bound}
\end{equation}
Since the levels are ordered, this common intersection is nonempty
when $\lambda_3-\lambda_1<2|w|$, and gives the guaranteed empty interval
\begin{equation}
\mathcal J(k)=(\lambda_3-|w|,\lambda_1+|w|).
\label{eq:lftw-second-gap}
\end{equation}
Thus an energy in the spectrum must belong to the union of the
three closed intervals in Eq.~\eqref{eq:lftw-first-bound}, but cannot
belong to their common open intersection.
Both constraints apply simultaneously.

\subsection{Application to $\rho(E,k)$}

Near $k=\pm\pi/3$, the bridge amplitude tends to zero, whereas
the triangle levels tend to $-2t_b,t_b,t_b$.
The first criterion therefore guarantees a gap over a nonzero
interval of $k$ near each endpoint, for any fixed finite $t_a/t_b$.
At the endpoints themselves, the spectrum consists only of these
triangle levels.

For $k=0$ and $t_a=t_b=t$, one has
$\lambda_1=\lambda_2=-t$, $\lambda_3=2t$ and $|w|=2t$. The second criterion then excludes
$(0,t)$. By continuity, this guaranteed gap also persists for
$k$ in a neighbourhood of zero.

These are sufficient conditions for empty intervals, not equations
for the exact band edges. As emphasized by Ducastelle, such
bounds need not be attained. Failure of either criterion does not
establish that a gap has closed. The Green-function calculation
is needed to determine the actual continuous-band boundaries and
to identify possible discrete levels, which are also constrained
by the same spectral enclosures.
A gap in one sector does not by itself imply a gap in the averaged
density $\rho(E)$, since other sectors may contribute at the same energy.

\begin{figure}[tbp]
\centering
\IfFileExists{b3_density_gap_bounds.pdf}{%
\includegraphics[width=\linewidth]{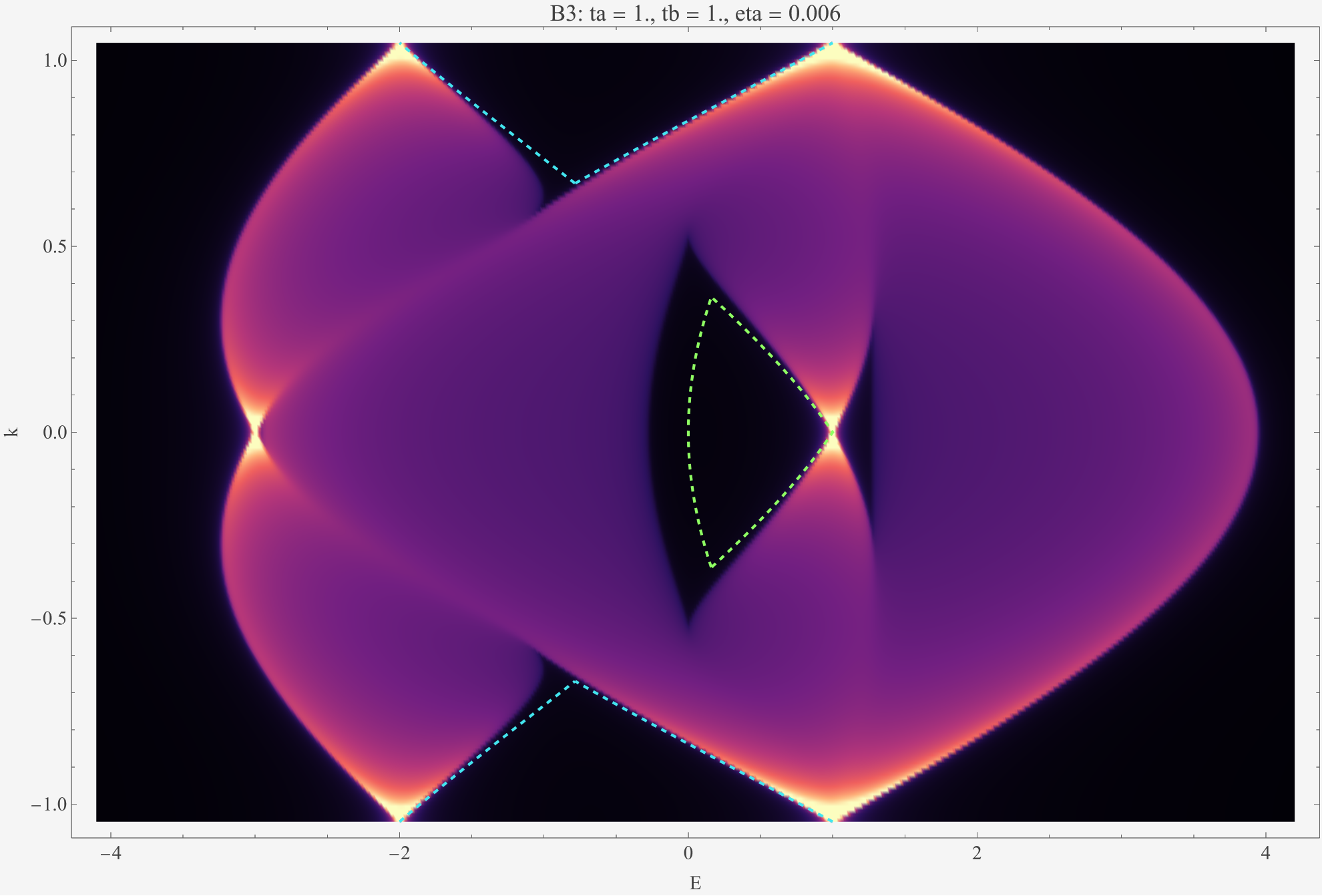}%
}{%
\fbox{\parbox[c][4cm][c]{0.9\linewidth}{\centering
Insert the density plot of $\rho(E,k)$ with the spectral bounds.}}%
}
\caption{Bloch-resolved density of states for $t_a=t_b=1$.
The superimposed curves delimit the guaranteed empty intervals
$\mathcal I_j(k)$ and $\mathcal J(k)$, obtained from the triangle
levels and the bridge amplitude. These intervals occupy only part
of the gaps found from the Green function. Any finite broadening
used in the background plot produces tails inside the exact gaps.}
\label{fig:lftw-bounds}
\end{figure}

Figure~\ref{fig:lftw-bounds} compares these bounds with the Bloch-resolved density of states $\rho(E,k)$ obtained from the Green function. The boundaries of the guaranteed empty intervals $\mathcal I_j(k)$ and $\mathcal J(k)$ are superimposed on the density plot.

The calculated gaps extend beyond these guaranteed intervals. At finite numerical broadening $\eta>0$, small tails remain visible even inside intervals that are strictly empty in the exact spectrum.

\section{Lauricella representation of the averaged Green function}
\label{app:analytic}

We seek an analytic expression for the density of states $\rho(E)$ (Eq.~\ref{eq:rho}), which is given by an integral over the vertical quasi-momentum in the Brillouin zone. This calculation was performed by an AI (ChatGPT). For the sake of completeness, we give here the main result. The result was checked by the author by comparison with  independently calculated spectral  moments, as discussed below.

We first evaluate the averaged
Green function,
\[
\overline G(z)=\frac{3}{2\pi}
\int_{-\pi/3}^{\pi/3}G_{AA}(z,k)\,dk,
\qquad \operatorname{Im}z>0.
\]
Throughout this appendix, $t_a=t_b=1$.

The calculation proceeds through successive changes of variable.
We first replace $k$ by $c=\cos(3k)$, then introduce $x=z-s$,
where $s$ is the self-energy. The self-consistency equation
expresses $c$ as a rational function of $x$, transforming the
Bloch average into an algebraic integral. Factoring the polynomial
under its square root and rescaling between the two physical
endpoints brings this integral to Euler form.
A partial-fraction decomposition then identifies a finite
combination of Lauricella functions \cite{Lauricella1893,AppellKampe1926}.

The averaged Green function can be written as
\begin{align}
\overline G(z)=\frac{1}{\mathcal C}\Bigg[
&z(1-z)F_D^{(4)}
 \left(\tfrac12;\boldsymbol b;1;\boldsymbol\xi\right)
\nonumber\\
&-\frac{zL}{2}F_D^{(4)}
 \left(\tfrac32;\boldsymbol b;2;\boldsymbol\xi\right)
\nonumber\\
&+\sum_{\nu=1}^{3}B_\nu F_D^{(5)}
 \left(\tfrac12;\boldsymbol b,1;1;
 \boldsymbol\xi,y_\nu\right)
\Bigg],
\label{eq:FD}
\end{align}
where $\boldsymbol b=(1/2,1/2,1/2,1/2)$.
All remaining parameters depend on $z$ and are defined by
\[
\begin{gathered}
L=x_1-z,\qquad
\xi_j=\frac{L}{r_j-z},\qquad
y_\nu=\frac{L}{p_\nu-z},\\
\mathcal C^2=z^2\prod_{j=1}^{4}(z-r_j),\qquad
B_\nu=
\frac{N'(p_\nu)Q(p_\nu)-N(p_\nu)Q'(p_\nu)}
{(z-p_\nu)R'(p_\nu)}.
\end{gathered}
\]
Here $x_1,x_2$ are the roots of
$zx^2+(2-z^2-z)x+z^2+2z-4$, with $x_1$ selected
by the physical self-energy, and
\[
(r_1,r_2,r_3,r_4)=
\left(1,-1,\frac2z-1,x_2\right).
\]
The $p_\nu$ are the roots of $R$, with
\[
\begin{aligned}
Q(x)&=x^2-x+z-1,\\
N(x)&=-zx^3+z^2x^2-zx-z^2+2,\\
R(x)&=x^3-x^2+(2z-3)x+2-z^2.
\end{aligned}
\]
Primes denote derivatives with respect to $x$.

Here $F_D^{(m)}$ denotes the Lauricella function with the
Euler-type integral representation
\[
F_D^{(m)}(a;\boldsymbol b;c;\boldsymbol y)
=
\frac{\Gamma(c)}{\Gamma(a)\Gamma(c-a)}
\int_0^1
t^{a-1}(1-t)^{c-a-1}
\prod_{j=1}^{m}(1-y_jt)^{-b_j}\,dt,
\]
initially for $\operatorname{Re}c>\operatorname{Re}a>0$
and arguments away from the integration-path singularities.

The root $x_1$, the sign of $\mathcal C$, and the branches
of the Lauricella functions must be chosen consistently.
They are fixed by continuation from large energy in the
upper half-plane, where $\overline G(z)\sim1/z$.

The density of states follows from
\begin{equation}
\rho(E)=-\frac{1}{\pi}
\lim_{\eta\downarrow0}
\operatorname{Im}\overline G(E+\mathrm i\eta).
\label{eq:rho-lauricella}
\end{equation}
At finite $\eta>0$, the same expression gives the
Lorentzian-broadened density used in numerical plots.

We checked the analytical expression for the density of states by comparing its moments with those computed independently from powers of the $\Gamma_3$ adjacency matrix. These moments count walks returning to the origin. The moments through order sixteen are listed in Table~2 and agree, within numerical precision, with those obtained from the analytical expression.

\begin{table}[ht]\centering
\caption{Moments of the $\Gamma_3$ spectrum, checked through
order 16. $\mu_0=1$, $\mu_1=0$.}
\begin{tabular}{rr@{\qquad}rr}\toprule
$n$&$\mu_n$&$n$&$\mu_n$\\\midrule
2&4&10&26014\\3&0&11&49456\\4&28&12&299452\\
5&10&13&701818\\6&244&14&3624478\\
7&210&15&9818140\\8&2412&16&45615244\\9&3366&&\\\bottomrule
\end{tabular}
\end{table}

\section{Origin of the logarithmic singularities}
\label{app:logarithmic}

 Singularities in the density of states deserve particular attention, notably because they govern the long-time quantum
return (see Sec.~\ref{sec:quantum-return}).

A familiar example is the logarithmic van Hove singularity associated with a saddle point of a two-dimensional dispersion
\cite{LogVanHove,LogGraphene}. At such a point, the energy increases along one direction and decreases along the other.

Locally,
\[
E-E_s=\alpha q_1^2-\beta q_2^2,
\qquad \alpha,\beta>0,
\]
where $q_1,q_2$ measure momentum relative to the saddle point.

The two quadratic contributions can compensate each other.
Introducing $u=\sqrt{\alpha}\,q_1+\sqrt{\beta}\,q_2$
and $v=\sqrt{\alpha}\,q_1-\sqrt{\beta}\,q_2$ gives
$E-E_s=uv$. In the density-of-states integral, fixing
the energy then sets $v=(E-E_s)/u$ and leaves an integral
proportional to $du/|u|$. As $E$ approaches $E_s$, its
lower cutoff tends to zero, producing
\[
\rho(E)\propto\log\frac{E_0}{|E-E_s|},
\]
where $E_0$ is an energy scale set by the region in which
the quadratic approximation applies.

Such logarithmic divergences are not restricted to two-dimensional systems; they can also occur in three dimensions for particular dispersion relations.

 For the present graph, the Bloch variable $k$ describes only the periodic vertical direction. The total density of states is obtained by averaging the sector densities $\rho(E,k)$ over $k$. Near particular values of $k$, spectral weight concentrates around the energies $E=-3,-2,1$. As $E$ approaches one of these energies, the contribution from neighbouring sectors grows logarithmically after integration over $k$. The divergence therefore reflects how the sector spectra evolve with $k$, rather than the weight of an isolated exceptional sector. Local expansions of the Green-function equation establish this behaviour and determine its coefficient.

Let us examine this mechanism in more detail. The total density is the vertical Bloch average given in Eq.~\ref{eq:rho}.

Consider first the discrete level at $E=-3$ in the $k=0$ sector. It carries spectral weight $1/6$ and is separated from the continuous spectrum by a gap.

As $k$ moves away from zero, this level spreads into
a narrow continuous band near $E=-3$.
At each fixed $k$, integrating $\rho(E,k)$ over this
band gives a spectral weight that tends to $1/6$
as $k\to0$, while the band width vanishes.

The width of this band follows from the local self-consistency equation. Writing
\[
E=-3+\delta,\qquad s=-2+\sigma,
\]
its leading expansion near $k=0$ gives
\[
(\sigma+\delta)^2\simeq4\delta^2-9k^2.
\]
The self-energy acquires an imaginary part when
$|\delta|<3|k|/2$. Thus, to leading order, the narrow
band occupies
\[
-3-\frac32|k|<E<-3+\frac32|k|.
\]
Its width is proportional to $|k|$. Since its integrated
weight tends to a nonzero value, its density increases
as the band narrows.

More precisely, the same expansion gives the scaling form
\begin{equation}
\rho(-3+\delta,k)\simeq
\frac{1}{|k|}
\Phi_{-3}\!\left(\frac{\delta}{|k|}\right),
\label{eq:logscaling}
\end{equation}

Here $y=(E+3)/|k|$ is the rescaled energy.
To leading order, plotting $|k|\rho(E,k)$ against $y$
gives the same curve $\Phi_{-3}(y)$ for all sufficiently
small nonzero $k$.

 The factor $1/|k|$ compensates for this shrinking width. The local calculation gives
$\Phi_{-3}(0)=1/(6\pi)$.

For an energy close to $-3$, sectors satisfying $|\delta|\ll|k|\ll1$ therefore contribute approximately $1/(6\pi|k|)$. 
At fixed energy $E=-3+\delta$, the narrow band contributes
only for $|k|>2|\delta|/3$, to leading order.
This provides the lower integration limit responsible
for the logarithmic dependence on $|\delta|$.

Integrating over the sectors on both sides of zero then gives
\begin{equation}
\rho(-3+\delta)
=\frac{1}{2\pi^2}\log\frac{1}{|\delta|}+O(1).
\label{eq:log-minus-three}
\end{equation}
The logarithm thus comes from integrating a contribution proportional to $1/|k|$, rather than from the discrete weight of the single sector $k=0$.

Local expansions near the other exceptional sectors give the logarithmic divergences at $E=-2$ and $E=1$ by the same mechanism. At a Brillouin-zone endpoint, the distance from the exceptional quasi-momentum is measured from inside the zone. For $E=1$, contributions arise both near $k=0$ and near the zone endpoints. The corresponding amplitudes and their contributions are gathered in  Table~\ref{tab:singularities}.

\begin{table}[ht]\centering
\caption{Local sector profiles and coefficients of the integrated
logarithms, for unit hopping. The factor of two counts the two sides
of $k=0$, or the two one-sided zone endpoints; the endpoints are not
additional independent Bloch sectors.}

\begin{tabular}{cccl}\toprule
$E_s$ & $k_s$ & $\rho(E_s,k)\sim A_s/|q|$ & Contribution to $C_s$\\\midrule
$-3$ & $0$ & $A_s=1/(6\pi)$ & $1/(2\pi^2)$\\
$-2$ & $\pm\pi/3$ & $A_s=\sqrt2/(9\pi)$ & $\sqrt2/(3\pi^2)$\\
$1$ & $0$ & $A_s=1/(6\pi)$ & $1/(2\pi^2)$\\
$1$ & $\pm\pi/3$ & $A_s=1/(6\pi)$ & $1/(2\pi^2)$\\\bottomrule
\end{tabular}
\label{tab:singularities}
\end{table}

\section{Other closures of $\Gamma_3$ }
\label{app:other closures}
In Sec.~\ref{sec:closures}, we described the particular closure of $\Gamma_3$  that identifies $4\pi$ rotations with the identity. Here  we describe some other closures, which lead to  interesting different  graphs. This appendix collects standard results on quotients of $B_3$, following in particular Ref.~\cite{FunarKohno2014} (see also Ref.~\cite{Coxeter1959}). No originality is claimed for these constructions; they are included to place the graph closures considered here in a broader context.

\subsection{Closing a prescribed path: triangle-group quotients}

Starting from the central periodization above, impose the additional rule
\begin{equation}
 \sigma_1^N=(b^{-1}a)^N=e,\qquad N\geq3.
 \label{eq:closures-path}
\end{equation}
It closes a prescribed path of $2N$ edges, alternating between the two kinds of links. After projecting out the remaining centre, the base group is

\begin{equation}
 \Delta(2,3,N)=\left\langle\bar a,\bar b\ \middle|\
 \bar a^2=\bar b^3=(\bar b^{-1}\bar a)^N=e\right\rangle.
 \label{eq:closures-triangle-group}
\end{equation}

Its geometry is spherical for $N=3,4,5$, Euclidean for $N=6$, and hyperbolic for $N\geq7$. The corresponding base graph is obtained from the regular tiling $\{N,3\}$ by replacing each vertex with a triangle. The resulting vertex configuration is $(3,2N,2N)$: every vertex belongs to one triangle and two $2N$-gons. The tree of triangles has acquired finite circuits between its triangles. For $N\geq6$, however, the base and the full graph are still infinite.

\subsection{Finite matrix quotients by reduction modulo an integer}
\label{app:closures-matrices}

A different prescription identifies words whose matrices agree modulo
an integer $N$. The representation
\begin{equation}
 \sigma_1\longmapsto U=\begin{pmatrix}1&1\\0&1\end{pmatrix},
 \qquad
 \sigma_2\longmapsto V=\begin{pmatrix}1&0\\-1&1\end{pmatrix}
 \label{eq:closures-integer-matrices}
\end{equation}
satisfies the braid relation and maps $Z$ to $-I$. Already over the integers, its kernel is $\langle Z^2\rangle$, giving $B_3/\langle Z^2\rangle\simeq\mathrm{SL}(2,\mathbb Z)$.
 Thus this representation automatically implements the case discussed in Sec.~\ref{sec:closures}; no separate physical belt-trick assumption is required to define it.

Reducing its entries modulo $N$ gives the finite group $\mathrm{SL}(2,\mathbb Z/N\mathbb Z)$ \cite{BDOS}. It automatically satisfies the path closure of Eq.~\eqref{eq:closures-path}, because
\[
 U^N=\begin{pmatrix}1&N\\0&1\end{pmatrix}\equiv I\pmod N.
\]

Since matrix reduction modulo $N$ satisfies both $Z^2=e$ and
$\sigma_1^N=e$, the standard quotient construction gives a surjective
homomorphism

\begin{equation}
 B_3/\langle\!\langle Z^2,\sigma_1^N\rangle\!\rangle
 \longrightarrow \mathrm{SL}(2,\mathbb Z/N\mathbb Z).
 \label{eq:closures-comparison}
\end{equation}
Here the double brackets denote the normal subgroup generated by the displayed elements: taking this quotient imposes the two relations and all their algebraic consequences. The map need not be an isomorphism.

For prime $p$, the matrix group has order $p(p^2-1)$, giving $24$, $120$ and $336$ for $p=3,5,7$.

For $N=5$, the two constructions coincide, while
for $N=7$, the contrast is substantial: closing only the prescribed path, in addition to the central periodization, leaves the infinite hyperbolic base associated with $\Delta(2,3,7)$.
Matrix reduction adds identifications that give the finite base group $\mathrm{PSL}(2,\mathbb F_7)$. 
The associated $\{7,3\}$ map lies on the genus-three Klein quartic and
has $56$ vertices, $84$ edges and $24$ heptagonal faces \cite{Klein}.

\begin{figure}[H]
\centering
  \includegraphics[width=0.78\columnwidth]{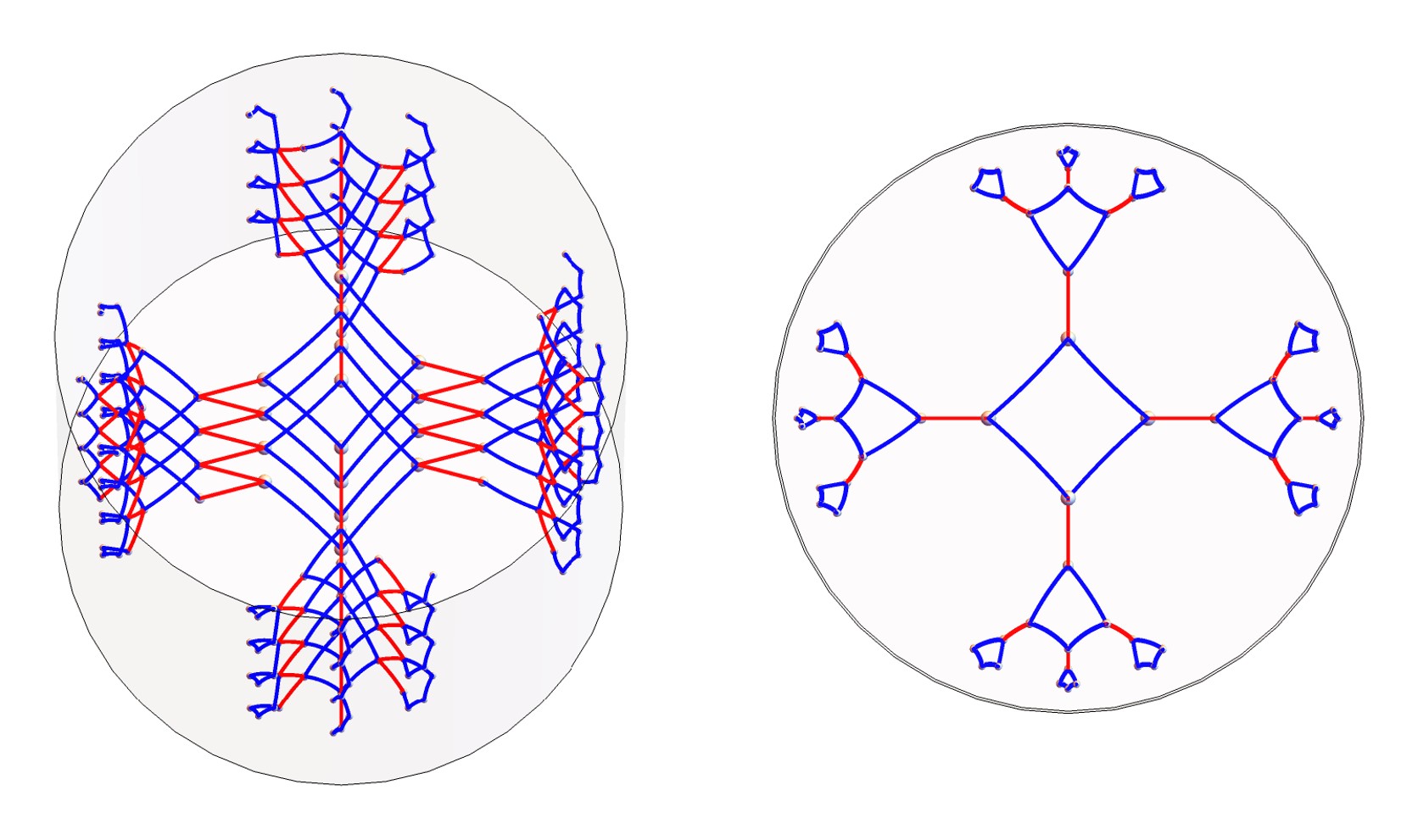}
\caption{Graph with order-four helices and coordination four. The construction is similar to that of $\Gamma_3$, but with (left) order 4 helices, and (right) a Hecke group $\mathcal{H}_4$ graph on the horizontal $\mathbb{H}^2$ part.}

\label{fig:order4-example}
\end{figure}

\section{Two further graphs in $\mathbb{H}^{2}\times\mathbb{R}$}
\label{app:further-graphs}

Two related constructions illustrate how the geometry of the helices and the links between them affects the spectrum. We present these
structures and their spectra without detailing the calculations, which follow the same methods as those used for the Cayley graph
of $B_3$. 

In the these examples, all hopping amplitudes are set to unity. The spectral figures show the density resolved in the vertical Bloch wave number, $\rho_\eta(E,k)$, and its normalized average over $k$, $\rho_\eta(E)$. They are evaluated at $E+i\eta$, with $\eta=0.01$. The singularities described below refer to the limit $\eta\to0^+$; the finite broadening rounds them in the plots. Note that the spectral densities shown below were checked against the first sixteen moments computed independently  from the adjacency matrices of the graphs.

\begin{figure}[H]
\includegraphics[width=\linewidth]{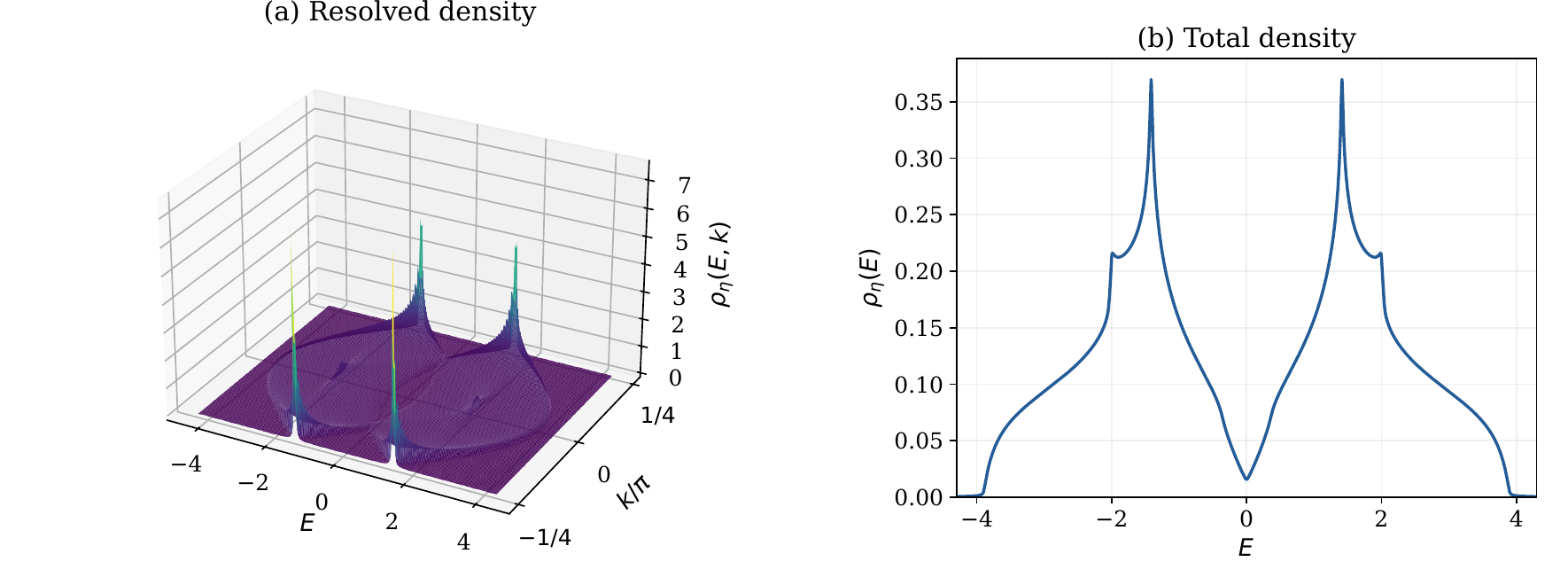}
\caption{Graph with order-four helices and coordination four.
(a) density resolved in $k$;
(b) total density. All hoppings are unity and $\eta=0.01$.
The peaks near $\pm\sqrt{2}$ are broadened  logarithmic divergences;
the shoulders near $\pm2$ are rounded finite fourth-root cusps.}
\label{fig:order4-example-spectrum}
\end{figure}

\subsection{Order-four helices: coordination four}
\label{app:order-four}

The first graph is obtained by replacing the order-three helices of the $B_3$ construction by order-four helices. Its base is the Hecke graph
$\mathcal{H}(4)$, with square units in place of triangles, while the coordination remains four. Figure~\ref{fig:order4-example} shows the graph, and Figure~\ref{fig:order4-example-spectrum} shows its density of states. We choose the height increment along an order-four helix as the unit, giving a vertical period of four and a Bloch interval $[-\pi/4,\pi/4]$.

The total density is even in energy. It has two logarithmic divergences at $E=\pm\sqrt{2}$. Near the endpoints of the Bloch interval, the effective coupling between square units vanishes and the spectral weight concentrates near these energies; the average over $k$ produces the logarithms. A different singularity occurs at $E=\pm2$: the density remains finite but has a fourth-root cusp, with an unbounded slope and unequal leading coefficients on its two sides. These cusps originate from the sector $k=0$. The central minimum is finite and strictly positive.

\begin{figure}[H]
\centering
  \includegraphics[width=0.78\columnwidth]{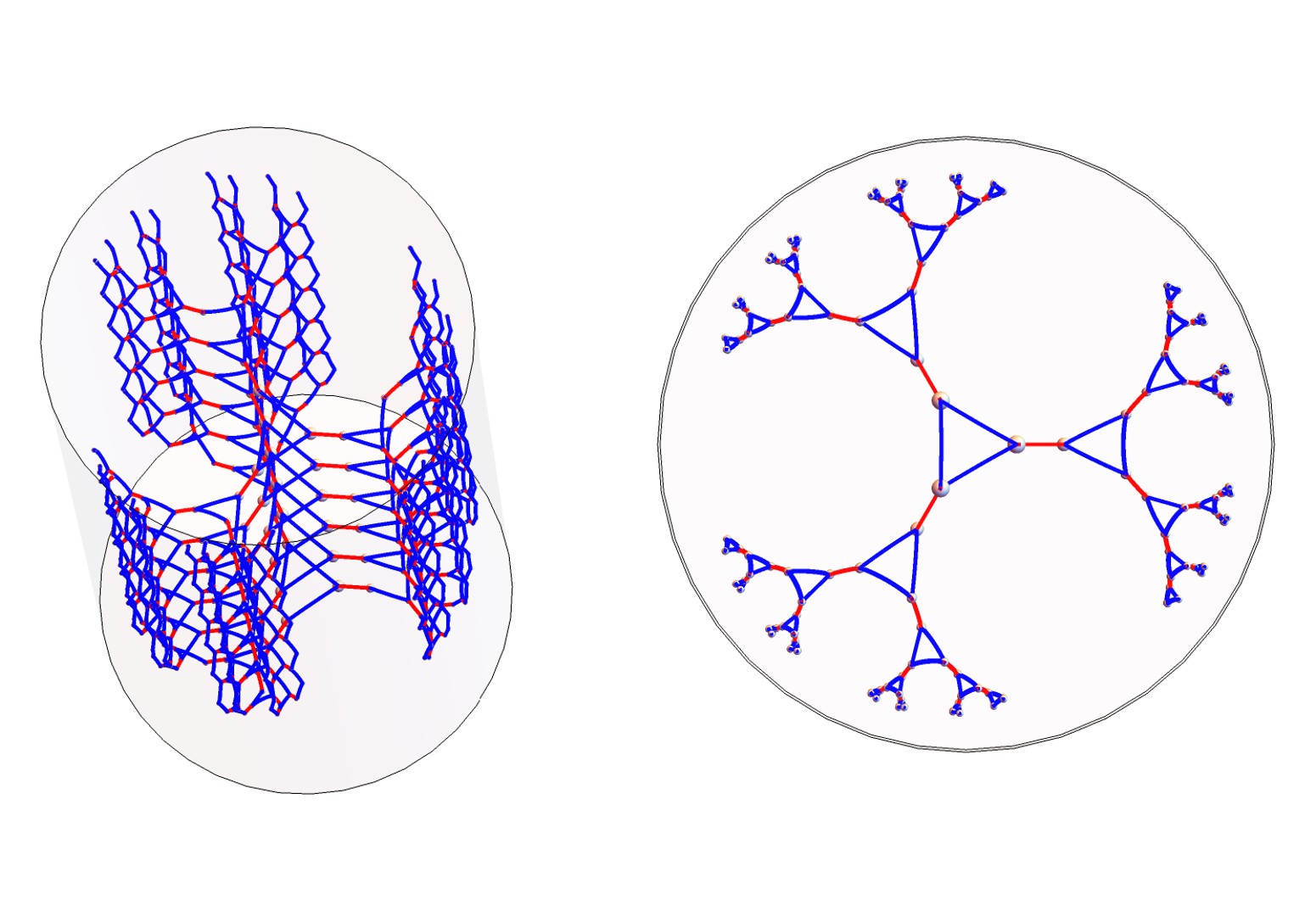}
\caption{
Trivalent graph with horizontal interhelix link. The construction is similar to that of $\Gamma_3$, but with (left) order-three helices, and (right) a Hecke group $\mathcal{H}_3$ graph on the horizontal $\mathbb{H}^2$ part.}

\label{fig:order3-example}
\end{figure}

\begin{figure}[H]
\includegraphics[width=\linewidth]{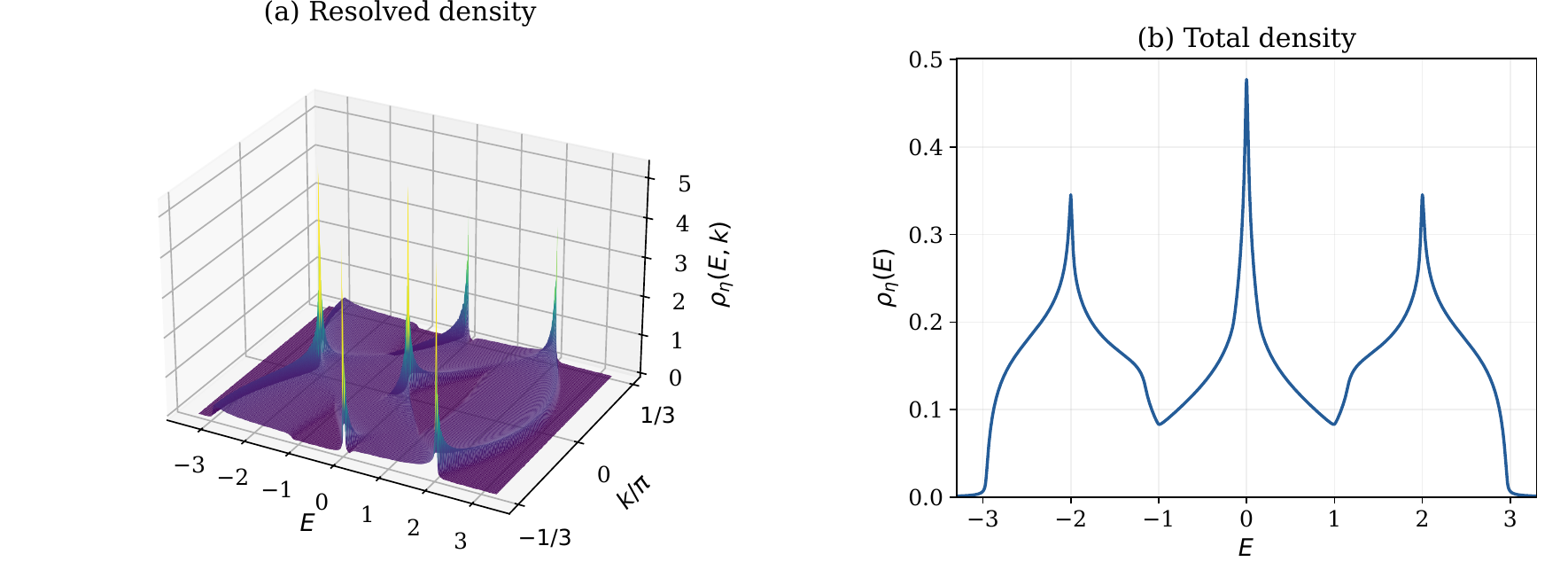}
\caption{Graph with order-three helices, horizontal links and coordination
three. (a) density resolved in
$k$; (b) total density. All hoppings are unity and $\eta=0.01$.
The three peaks are broadened logarithmic divergences at $0$ and $\pm2$;
the minima near $\pm1$ are rounded finite corners.}
\label{fig:order3-example-spectrum}
\end{figure}

\subsection{Order-three helices with horizontal links: coordination three}
\label{app:tricoordinated}

The second graph retains the Hecke $\mathcal{H}(3)$ base and the order-three
helices (see Fig.~\ref{fig:order3-example}). Between neighbouring helices, the pair of inclined links is
replaced by a single horizontal link, so that there is no vertical offset
and the coordination is three. Each vertex has two neighbours along its
helix and one horizontal neighbour. The horizontal hopping is independent
of $k$, whereas the phase accumulated around a triangular base unit
retains the vertical Bloch dependence. With the height increment along a
helix set to unity, the vertical period is three and the Bloch interval
is $[-\pi/3,\pi/3]$.

As shown in Fig.~\ref{fig:order3-example-spectrum}, the total density is
again even in energy, but now has three logarithmic divergences, at
$E=0$ and $E=\pm2$. The coefficient of the central logarithm is twice
that of either lateral logarithm. These divergences arise from spectral
weight concentrating near special vertical Bloch sectors and become
rounded peaks at finite $\eta$. The minima at $E=\pm1$ have a different
character: the density is continuous and finite, with a finite jump in
its first derivative. Thus these minima are corners rather than
divergences or fourth-root cusps.




\begin{thebibliography}{99}

\bibitem{LM} J. M. Leinaas and J. Myrheim, On the theory of identical particles,
\emph{Nuovo Cimento B} \textbf{37}, 1--23 (1977).

\bibitem{Nayak} C. Nayak, S. H. Simon, A. Stern, M. Freedman and S. Das Sarma,
Non-Abelian anyons and topological quantum computation,
\emph{Rev. Mod. Phys.} \textbf{80}, 1083--1159 (2008).

\bibitem{Bonesteel} N. E. Bonesteel, L. Hormozi, G. Zikos and S. H. Simon,
Braid Topologies for Quantum Computation,
\emph{Phys. Rev. Lett.} \textbf{95}, 140503 (2005).

\bibitem{Mosseri08} R. Mosseri,
A geometrical approach to SU(2) navigation with Fibonacci anyons,
\emph{J. Phys. A: Math. Theor.} \textbf{41}, 175302 (2008).
\href{https://doi.org/10.1088/1751-8113/41/17/175302}
{doi:10.1088/1751-8113/41/17/175302}.

\bibitem{NGV} S. K. Nechaev, A. Yu. Grosberg and A. M. Vershik,
Random walks on braid groups: Brownian bridges, complexity and statistics,
\emph{J. Phys. A: Math. Gen.} \textbf{29}, 2411--2433 (1996).


\bibitem{NVBrownian} S. Nechaev and R. Voituriez,
Conformal Geometry and Invariants of 3-strand Brownian Braids,
\emph{Nucl. Phys. B} \textbf{714}, 336--356 (2005).


\bibitem{Thiffeault} J.-L. Thiffeault and M. D. Finn,
Topology, Braids, and Mixing in Fluids,
\emph{Phil. Trans. R. Soc. A} \textbf{364}, 3251--3266 (2006).

\bibitem{Boyland} P. Boyland, M. Stremler and H. Aref,
Topological fluid mechanics of point vortex motions,
\emph{Physica D} \textbf{175}, 69--95 (2003).


\bibitem{NV} S. Nechaev and R. Voituriez,
Random walks on hyperbolic groups and their Riemann surfaces,
\href{https://arxiv.org/abs/math-ph/0012037}{arXiv:math-ph/0012037}
(2000).


\bibitem{V} R. Voituriez,
Random walks on the braid group $B_3$ and magnetic translations
in hyperbolic geometry,
Nucl. Phys. B \textbf{621}, 675--688 (2002).
doi:10.1016/S0550-3213(01)00590-9.

\bibitem{VM} J. Vidal and R. Mosseri,
Kitaev model in regular hyperbolic tilings,
\emph{Phys. Rev. B} \textbf{112}, 195106 (2025);
\href{https://arxiv.org/abs/2506.17981}{arXiv:2506.17981}.

\bibitem{MMfree} J. Mairesse and F. Math\'eus,
Random walks on free products of cyclic groups,
\emph{J. London Math. Soc.} (2) \textbf{75}, 47--66 (2007).
\href{https://doi.org/10.1112/jlms/jdl006}{doi:10.1112/jlms/jdl006}.

\bibitem{MMray} J. Mairesse and F. Math\'eus,
Randomly growing braid on three strands and the manta ray,
\emph{Ann. Appl. Probab.} \textbf{17}, 502--536 (2007).
\href{https://doi.org/10.1214/105051606000000754}{doi:10.1214/105051606000000754}.

\bibitem{Scott83}
P. Scott,
The Geometries of 3-Manifolds,
\emph{Bull. London Math. Soc.} \textbf{15}, 401--487 (1983).
\href{https://doi.org/10.1112/blms/15.5.401}
{doi:10.1112/blms/15.5.401}.

\bibitem{KarlssonKashaeva}
A. Karlsson and K. Kashaeva,
On the heat kernel of a Cayley graph of
$\operatorname{PSL}_2\mathbb Z$,
Int. Math. Res. Not. \textbf{2026}, rnag152 (2026).
doi:10.1093/imrn/rnag152.

\bibitem{ABcages}
Vidal, Julien and Mosseri, R{\'e}my and Dou{\ifmmode \mbox{\c{c}}\else \c{c}\fi{}}ot, Benoit, Aharonov-Bohm Cages in Two-Dimensional Structures, Phys. Rev. Lett. (vol 81), 5888--5891 (1998)



\bibitem{Ducastelle1974}
 F.~Ducastelle,
 Spectral limits in the tight-binding approximation,
 J. Physique \textbf{35}, 983--988 (1974),
 doi:10.1051/jphys:019740035012098300.
 
\bibitem{Lyons2000}
 Lyons, R.  Phase Transitions on Nonamenable Graphs. Journal of Mathematical Physics, 41(3) (2000), 1099-1126
 doi:10.1063/1.533179
 
 \bibitem{LyonsPeres2016}
R. Lyons and Y. Peres, Probability on Trees and Networks
 (Cambridge University Press, Cambridge, 2016).
 
\bibitem{MV23} R. Mosseri and J. Vidal,
Density of states of tight-binding models in the hyperbolic plane,
\emph{Phys. Rev. B} \textbf{108}, 035154 (2023).
\href{https://doi.org/10.1103/PhysRevB.108.035154}{doi:10.1103/PhysRevB.108.035154}.
 
 
\bibitem{feynman1965}
R.~P. Feynman, R.~B. Leighton and M.~Sands, 
\emph{The Feynman Lectures on Physics, Vol. III: Quantum Mechanics}, 
Addison-Wesley, Reading, MA, 1965, chap.~6.


\bibitem{Baez233}
J. C. Baez,
This Week's Finds in Mathematical Physics, Week 233
(May 20, 2006),
\url{https://math.ucr.edu/home/baez/week233.html}.
 
 \bibitem{Nemeth}
L. N\'emeth,
Pascal pyramid in the space $\mathbb H^2\times\mathbb R$,
\emph{Math. Commun.} \textbf{22}, 211--225 (2017).
\href{https://arxiv.org/abs/1701.06022}{arXiv:1701.06022}.

\bibitem{SzirmaiH2R}
J. Szirmai,
Geodesic ball packings in $\mathbb H^2\times\mathbb R$
space for generalized Coxeter space groups,
\emph{Math. Commun.} \textbf{17}, 151--170 (2012).
\href{https://hrcak.srce.hr/82993}{Open-access article}.

 \bibitem{Lauricella1893}
G.~Lauricella,
Sulle funzioni ipergeometriche a pi\`u variabili,
Rend. Circ. Mat. Palermo \textbf{7}, 111--158 (1893),
doi:10.1007/BF03012437.

\bibitem{AppellKampe1926}
P.~Appell and J.~Kamp\'e de F\'eriet,
\textit{Fonctions hyperg\'eom\'etriques et hypersph\'eriques;
polyn\^omes d'Hermite}
(Gauthier-Villars, Paris, 1926).

\bibitem{LogVanHove} L. Van Hove,
The Occurrence of Singularities in the Elastic Frequency Distribution
of a Crystal, \emph{Phys. Rev.} \textbf{89}, 1189--1193 (1953).
\href{https://doi.org/10.1103/PhysRev.89.1189}{doi:10.1103/PhysRev.89.1189}.

\bibitem{LogGraphene} A. H. Castro Neto, F. Guinea, N. M. R. Peres,
K. S. Novoselov and A. K. Geim,
The electronic properties of graphene,
\emph{Rev. Mod. Phys.} \textbf{81}, 109--162 (2009).
\href{https://doi.org/10.1103/RevModPhys.81.109}{doi:10.1103/RevModPhys.81.109}.


\bibitem{FunarKohno2014}
L.~Funar and T.~Kohno,
On Burau's representations at roots of unity,
\textit{Geometriae Dedicata} \textbf{169}, 145--163 (2014).

\bibitem{Coxeter1959}
H.~S.~M.~Coxeter,
On factors of braid groups,
in \textit{Proceedings of the Fourth Canadian Mathematical
Congress, Banff, 1957}
(University of Toronto Press, Toronto, 1959), pp.~95--122.


\bibitem{BDOS} P. Bellingeri, C. Damiani, O. Ocampo and C. Stylianakis,
Powers of half-twists and congruence subgroups of braid groups,
\href{https://arxiv.org/abs/2511.08472}{arXiv:2511.08472} (2025).

\bibitem{Klein} C. Goodman-Strauss, A Woven Klein Quartic,
\emph{Bridges 2024 Conference Proceedings}, 561--566 (2024),
\href{https://archive.bridgesmathart.org/2024/bridges2024-561.pdf}
{online proceedings}.



 
\end{thebibliography}
\end{document}